\pdfoutput=1
\documentclass[11pt,a4paper]{article}
\usepackage[T1]{fontenc}
\usepackage[utf8]{inputenc}
\usepackage{lmodern}
\usepackage[margin=2.5cm]{geometry}
\usepackage{amsmath,amssymb}
\usepackage{bm}
\usepackage{bbm}
\usepackage{booktabs}
\usepackage{float}
\usepackage[section]{placeins}
\usepackage{graphicx}
\usepackage{microtype}
\usepackage[authoryear,round]{natbib}
\usepackage{xcolor}
\usepackage[colorlinks=true,linkcolor=blue!45!black,citecolor=blue!45!black,urlcolor=blue!45!black]{hyperref}
\newcommand{\E}{\mathbb{E}}

\newcommand{\Cov}{\operatorname{Cov}}
\newcommand{\tr}{\operatorname{tr}}
\newcommand{\M}{\mathcal{M}}
\newcommand{\mdl}[1]{\texttt{#1}}
\newcommand{\PGA}{\mathrm{PGA}}
\newcommand{\PSmA}{\mathrm{PSmA}}
\newcommand{\MI}{\mathrm{MI}}
\newcommand{\dSS}{\delta\mathrm{S2S}}
\newcommand{\dB}{\delta\mathrm{B}}
\newcommand{\dW}{\delta\mathrm{W}}
\newcommand{\dInst}{\delta\mathrm{Inst}}
\newcommand{\hdSS}{\widehat{\delta\mathrm{S2S}}}
\newcommand{\bdSS}{\bm{\delta}_{\mathrm{S2S}}}
\newcommand{\hbdSS}{\widehat{\bm{\delta}}_{\mathrm{S2S}}}
\newcommand{\Rh}{R^{h}}
\newcommand{\vS}{v^2_{\mathrm{S2S}}}
\newcommand{\thS}{\theta_{\mathrm{S2S}}}
\newcommand{\thW}{\theta_{\mathrm{W}}}
\newcommand{\gS}{\gamma_{\mathrm{S2S}}}
\newcommand{\gB}{\gamma_{\mathrm{B}}}
\newcommand{\CS}{C_{\mathrm{S2S}}}
\newcommand{\D}{\mathcal{D}}

\title{Statistical data fusion of crowdsourced and seismological data for enhanced ground motion fields and ShakeMaps in Campi Flegrei}
\author{Lorenzo Tedesco\thanks{Department of Economics, University of Bergamo, Via dei Caniana 2, 24127 Bergamo, Italy. Corresponding author: \texttt{lorenzo.tedesco@unibg.it}.}
\and Jacopo Rodeschini\footnotemark[1]
\and Francesco Finazzi\footnotemark[1]}
\date{}

\begin{document}
\maketitle

\begin{abstract}
Ground motion fields and ShakeMaps are essential tools for earthquake risk mitigation and emergency response: ground motion fields describe the shaking expected for a hypothetical earthquake, whereas ShakeMaps depict the shaking of an earthquake that has just occurred. Their accuracy depends on the ground motion model and on the density of the seismological network. In urban areas, citizen seismology initiatives provide accelerations recorded by smartphones and macroseismic intensity reports sent by citizens, but these data are noisy, uncalibrated or subjective, which makes their fusion with station records challenging. We propose a multivariate spatial model that fuses station peak ground accelerations, smartphone accelerations and intensity reports through shared ground-motion components, including a site amplification term learned from past earthquakes. We apply it to 34 earthquakes that occurred in the Campi Flegrei area, Italy, between 2023 and 2026, using data from the Earthquake Network initiative and from seismological networks. Validation with held-out stations shows that smartphone accelerations improve the ShakeMaps where stations are sparse, while intensity reports allow intensity maps to be produced. As a by-product, the model provides a high-resolution site amplification map of Campi Flegrei, which is relevant for urban planning.
\end{abstract}


\section{Introduction}
   
    Ground motion fields (GMFs; \citealp{zerva2002spatial}) and ShakeMaps \citep{wald1999,worden2010} play a crucial role in earthquake risk mitigation, rapid impact assessment, and emergency response following significant seismic events. Their importance is particularly pronounced in urban areas, where the concentration of population, infrastructure, and critical services can substantially increase seismic risk. For a given region of interest, the accuracy of GMFs and ShakeMaps depends primarily on two factors: the reliability of the ground motion models adopted for the region and the spatial density of the seismological network used to record ground motions.
    Although denser seismic networks generally improve the accuracy of ground motion estimates, their deployment and operation entail substantial costs. Consequently, the deployment of high-density seismic networks remains limited to a relatively small number of urban areas worldwide \citep{scudero2023urban}.
    
    Over the past decade, several citizen seismology initiatives have emerged to harness public participation in the collection of valuable seismological data. The Earthquake Network (EQN) project \citep{finazzi2016} leverages smartphones to detect and measure ground shaking for earthquake early warning, while also enabling users to submit macroseismic intensity (MI) reports that capture their perceptions of earthquake intensity. Similarly, the LastQuake app \citep{bossu2018} facilitates rapid earthquake detection by monitoring user interactions with the application and supports the collection of MI reports. MyShake \citep{kong2016} also uses smartphones to monitor ground shaking and disseminate earthquake early warnings.

    A key advantage of these initiatives is their ability to provide valuable information in the areas where it is most needed, namely densely populated areas. However, citizen data are inherently affected by substantial biases and uncertainties. For example, acceleration measurements recorded by a smartphone at an unknown location within a building cannot be directly compared with those obtained from a seismological station. Similarly, MI reports submitted by citizens are not directly comparable with MI assessments performed by experts. 
    The effective use of citizen data requires a methodological framework that accounts for their inherent uncertainties and potential biases while integrating them with conventional seismological observations. A first framework for integrating seismological observations with smartphone-based accelerometric data was proposed by \citet{finazzi2025}. However, the framework has two main limitations. First, it relies on a multi-step procedure that does not support the propagation of uncertainty across successive stages of the analysis. Second, it does not incorporate MI reports, which often provide the densest spatial source of citizen-generated seismic information.
    To address these limitations, we develop a hierarchical multivariate spatial linear mixed model with crossed random effects. We then consider a sequence of increasingly complex model specifications to investigate the contribution of citizen seismology when integrated with conventional seismological data.
    The model fuses station peak ground accelerations, smartphone peak accelerations and MI reports through shared components of ground motion, including a site amplification term, which describes the amplification of the shaking due to local soil conditions and is learned from past earthquakes. All three datasets therefore inform both this term and the resulting GMFs, ShakeMaps and intensity maps.

    We focus on the Campi Flegrei caldera, located west of Naples, Italy, a densely populated area characterised by bradyseismic unrest, including ground uplift and frequent seismic activity \citep{chiodini2016,tramelli2022}. 

    The rest of the paper is organised as follows. We first present the available data in Section~\ref{sec:data}. In Section~\ref{sec:model} we introduce the ground-motion model and its variants. In Section~\ref{sec:estimation} we discuss the model estimation and the estimated parameters, site amplification term and between-event terms. Section~\ref{sec:prediction} describes how GMFs, ShakeMaps and intensity maps are obtained from the model and illustrates them on one earthquake of the catalogue. In Section~\ref{sec:validation} we assess the contribution of each dataset through a validation with held-out stations. Section~\ref{sec:conclusions} concludes the paper. Supplementary figures and tables and the technical details are given in the Supplementary material.
    	
	\section{Data description}\label{sec:data}

\begin{figure}[htbp]
		\centering
		\includegraphics[width=0.85\textwidth]{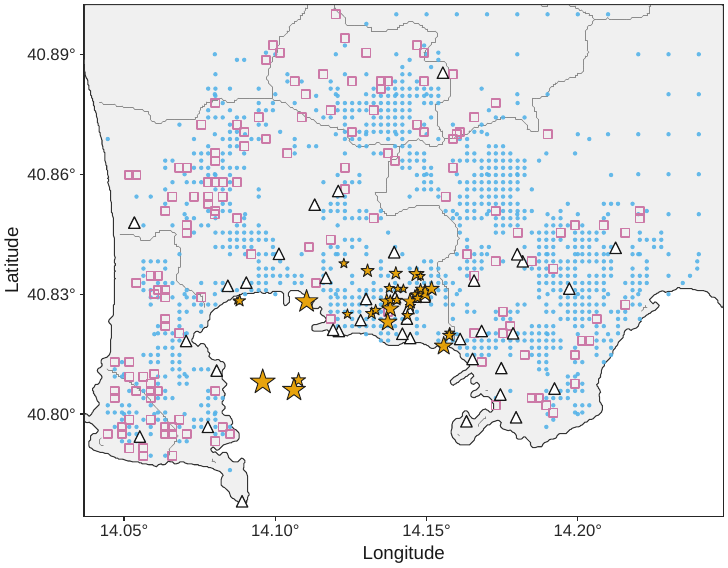}
		\caption{Spatial distribution of the 39 seismic stations (triangles), the 1096 cells of peak smartphone accelerations (PSmA cells, blue dots), the 144 cells of macroseismic intensity reports (MI cells, purple squares) and the epicentres of the 34 earthquakes (orange stars, with size increasing with magnitude).}
		\label{fig:map}
	\end{figure}

    This section provides an overview of the earthquakes that occurred in the Campi Flegrei area and were selected for this study, along with a description of the datasets used in the analysis.
    Only earthquakes meeting the following two criteria are included in the analysis: (a) they were detected by the EQN smartphone network, and (b) a ShakeMap was produced by the Istituto Nazionale di Geofisica e Vulcanologia (INGV) for the corresponding event. These events represent a subset of the full seismological catalogue, which also includes lower-magnitude events. Specifically, we consider earthquakes meeting the above conditions that occurred between 2 October 2023 and 21 May 2026, for a total of 34 events. Figure~\ref{fig:map} shows their epicentres, including the station sites.
    The duration magnitude (Md) ranges from Md $2.9$ to Md $4.6$, with a median of Md $3.4$. The magnitude distribution is given in Figure~\ref{fig:supp-magnitudes} in Section~\ref{app:figures} of the Supplementary material. The seismicity is shallow, with the hypocentral depths ranging from $0.52$ to $3.90$~km, with a median of $2.54$~km. The complete list of the earthquakes is given in Table~\ref{tab:catalogue} in Section~\ref{app:catalogue}.

	\subsection{Data sources and datasets}

    Seismological measurements for the selected earthquakes come from two main data sources: the national seismological network and the EQN smartphone network.
    The national seismological network provides measurements of peak ground acceleration (PGA), which is defined as the larger of the peak absolute accelerations recorded on the two horizontal components during an earthquake \citep{michelini2020}. For each seismic event, PGAs are available at the network monitoring stations.
    The EQN smartphone network provides peak smartphone acceleration (PSmA) measurements and MI reports. PSmA is analogous to PGA, but refers to the maximum acceleration recorded by a smartphone rather than by a ground-based seismic station. MI reports, on the other hand, describe the effects of the earthquake as perceived by smartphone users.
    A key difference between PSmAs and MI reports lies in the way the data are collected. PSmAs are automatically recorded by smartphones that implement seismic monitoring at the time of the earthquake, whereas MI reports are voluntarily submitted by users. Consequently, for a given earthquake, the number of PSmAs generally differs from the number of reports. 
    
    \subsubsection{Peak ground acceleration}\label{sec:pga}
    
    Seismic monitoring in the Campi Flegrei area is carried out by stations of the Italian National Seismic Network of INGV \citep{ingv2006iv}, of the Italian Strong Motion Network of the Civil Protection Department \citep{dpc1972it}, of the mobile seismic network of the INGV Osservatorio Vesuviano \citep{ingv2024ov} and of the Irpinia Seismic Network (ISNet). Over the study period, 39 stations of these networks recorded at least one of the 34 earthquakes.
    
    All stations are equipped with either an accelerometer or a broadband velocimeter.
    The distance from each station to its nearest neighbouring station has a median value of 0.73 km and a maximum value of 4.39 km.

    During the study period, as the seismic crisis evolved, some stations were relocated and/or new stations were installed. Consequently, the 34 selected earthquakes were recorded by a minimum of 15 and a maximum of 35 stations located in the Campi Flegrei area. Furthermore, the number of earthquakes recorded by each station ranges from 1 to 34, with a median of 23.
    The availability of multiple recordings at the same locations provides an opportunity to disentangle site effects associated with local ground conditions from variations related to the individual earthquake.

\begin{figure}[htbp]
		\centering
		\includegraphics[width=0.7\textwidth]{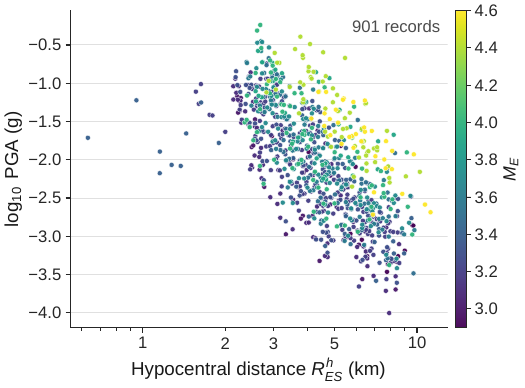}
		\caption{$\log_{10}$ PGA of the 901 station records as a function of hypocentral distance, with colour indicating earthquake magnitude. The distance axis is logarithmic.}
		\label{fig:pga}
	\end{figure}

    Figure~\ref{fig:pga} shows the 901 PGAs available for the 34 earthquakes, an average of 26.5 records per earthquake (Figure~\ref{fig:phones}A). The PGA decreases with hypocentral distance and increases with magnitude, and this magnitude and distance scaling is described by the ground motion model of Section~\ref{sec:model}.

    \subsubsection{Peak smartphone acceleration}

    Citizens participating in the EQN initiative contribute to seismic monitoring by making their smartphones available for data collection. When a smartphone is charging and not in use, the EQN app automatically activates its monitoring function. According to the algorithm described in \cite{finazzi2017}, the smartphone sends a trigger to a central server whenever its onboard accelerometer detects an acceleration exceeding a predefined threshold. Each trigger contains information about the smartphone's location and the maximum resultant acceleration measured over a 3-second time window.
    Triggers are processed by the server in real time for earthquake detection. Once an earthquake is detected, each smartphone that contributed to the detection is assigned a PSmA value, computed by analysing all the triggers sent by that smartphone during the earthquake.
    
    The EQN network is denser than the seismological network but is also highly dynamic. Its geometry at any given time depends on the number of smartphones actively monitoring and their respective locations. Network density is generally higher at night, when more citizens are likely to have their smartphones charging, than during the daytime.

\begin{figure}[htbp]
		\centering
		\includegraphics[width=\textwidth]{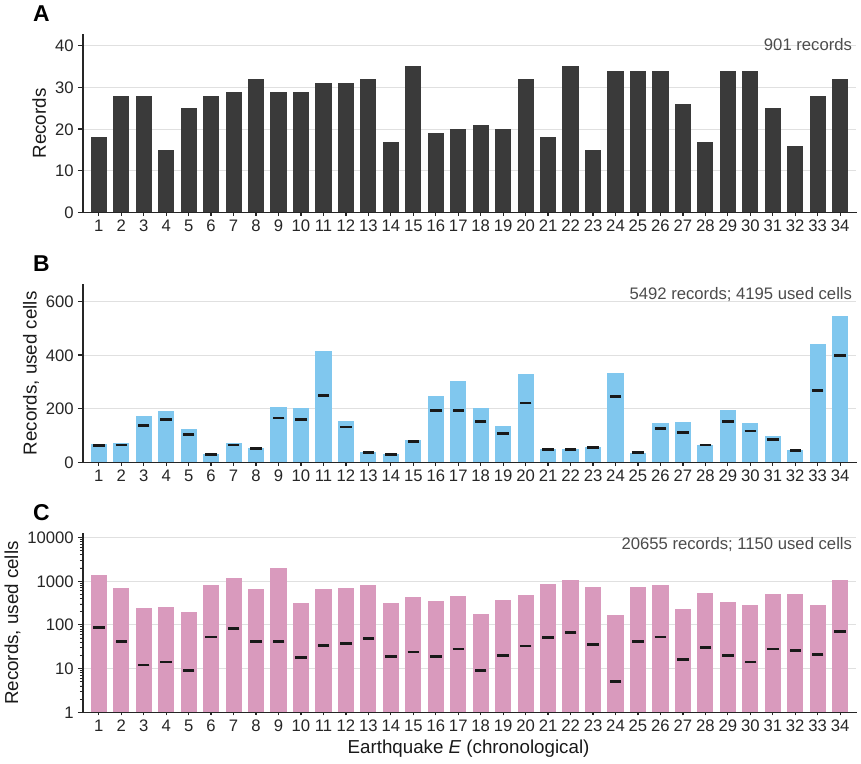}
		\caption{Number of observations for each earthquake (in chronological order) for: \textbf{A} PGA, \textbf{B} PSmA and \textbf{C} MI (logarithmic axis). Bars give the number of observations; in \textbf{B} and \textbf{C}, dashes indicate the number of cells in which they are averaged.}
		\label{fig:phones}
	\end{figure}

    For the 34 selected earthquakes, a total of 5,492 PSmA measurements are available, ranging from 32 to 544 per earthquake, with a median of 140. Since smartphones are not fixed to the ground and may be located on any floor of a building, PSmA may exhibit amplitude shifts relative to PGA (Figure~\ref{fig:supp-amplitudes}). To mitigate the influence of this variability, we average the PSmA measurements within a fixed spatial grid of 0.002° × 0.002° (approximately 0.22 km × 0.17 km in the Campi Flegrei area). This procedure yields 1,096 distinct grid cells containing at least one PSmA measurement, corresponding to a total of 4,195 cell observations across all earthquakes (Figure~\ref{fig:phones}B).
	
    \subsubsection{Macroseismic intensity reports}

    The EQN app allows users to report the MI of the shaking they perceived \citep{finazzi2020} by choosing the intensity from II to XII (see Table~\ref{tab:felt-levels}). A total of 20,655 MI reports are available for the 34 earthquakes. We exclude reports with intensity above VII, which are only $0.4\%$ of the total, and those located more than 30~km from the epicentre ($9.5\%$ of the total). Intensities above VII describe evident damage and partial or total collapse of buildings; such effects are not plausible for earthquakes of the magnitudes considered here, and the corresponding reports are treated as erroneous.

    MI is typically assigned by experts following a careful assessment of the effects of an earthquake. Since citizens generally lack the expertise required to provide reliable intensity estimates, we adopt the approach proposed in \cite{vannucci2025can}, averaging MI reports within spatial cells of 0.01° × 0.01° (approximately 1.11 km × 0.84 km in the Campi Flegrei area) to mitigate the influence of individual reporting uncertainties. This procedure also allows working with continuous instead of integer values.
    
\begin{figure}[htbp]
		\centering
		\includegraphics[width=\textwidth]{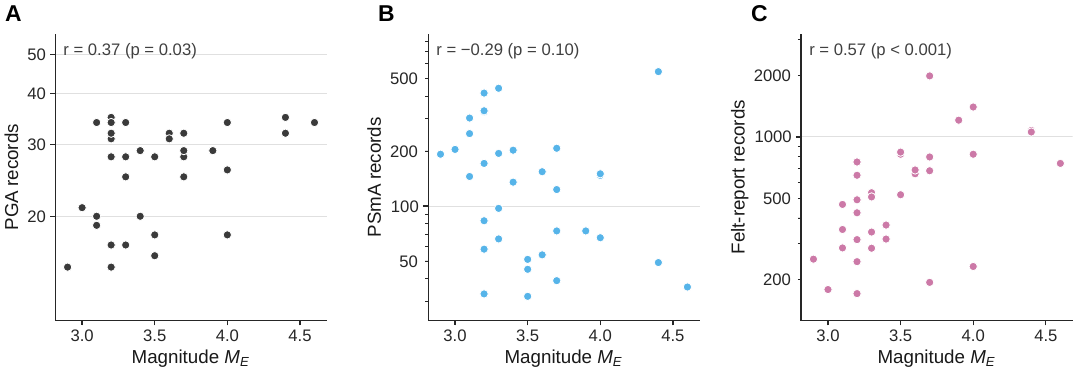}
		\caption{Number of observations for each earthquake against its magnitude for: \textbf{A} PGA, \textbf{B} PSmA and \textbf{C} MI (logarithmic axis). Each panel gives the correlation between magnitude and the logarithm of the number of observations, with its $p$-value.}
		\label{fig:counts-m}
	\end{figure}

    For a given earthquake, only cell averages based on at least five reports are retained. This results in a grid of 144 distinct cells and a total of 1150 cell averages across the 34 earthquakes, accounting for 11,025 reports ($53\%$ of the total reports received). The number of reports per retained cell has a median of seven and a maximum of 53. The average MI across cells range from $2.25$ to $5.20$ (Figure~\ref{fig:supp-felt} in Section~\ref{app:figures}). The numbers of reports and of retained cells for each earthquake are shown in Figure~\ref{fig:phones}C. Figure~\ref{fig:counts-m} relates the number of observations of each earthquake to its magnitude.
         
    \section{Statistical modelling}\label{sec:model}
        
    The modelling we propose is driven by the assumption that the observations from the three datasets (PGA, PSmA and MI) are related through shared components of ground motion. Moreover, as is customary in ground motion modelling \citep{alatik2010}, the variability of the ground motion around the isotropic decay is split into different components: a site-to-site term, which describes the amplification at a site and is common to all earthquakes, and a between-event and a within-event term, which vary from one earthquake to another. This decomposition allows site amplification to be learned from past earthquakes while accounting for the variability specific to each event.

	\subsection{The multivariate data fusion model}
    Let $E=1,\ldots,N$ be the index of the earthquake and let $S$ denote a generic site in the spatial domain. For earthquake $E$, write $M_E$ for its magnitude, $h_E$ for its hypocentral depth and $\Rh_{ES}$ for the hypocentral distance, in km, of site $S$. Throughout the paper, subscripts $\PGA$, $\PSmA$ and $\MI$ identify the respective dataset. Moreover, PGA and PSmA are expressed in units of standard gravity, $g=9.80665$~m\,s$^{-2}$.
    
    Let $Y_{\PGA,ES}$ denote the PGA recorded by a seismic station at site $S$ during earthquake $E$, $Y_{\PSmA,ES}$ the average of $n_{\PSmA,ES}$ PSmA measurements related to the cell with centre $S$ and $Y_{\MI,ES}$ the average of $n_{\MI,ES}$ MI observations related to the cell with centre $S$. We assume the following tri-variate model:
    
    \begin{align}
    \log_{10}\bigl[Y_{\PGA,ES}\bigr]
        &=
        f_{\PGA}\bigl(\Rh_{ES}\bigr)
        + \dSS_S + \dB_E
        + \dW_{\PGA,ES} + \dInst_{\PGA,ES},
        \label{eq:station}\\
        \log_{10}\bigl[Y_{\PSmA,ES}\bigr]
        &=
        f_{\PSmA}\bigl(\Rh_{ES}\bigr)
        + \gS\,\dSS_S + \gB\,\dB_E
        + \dW_{\PSmA,ES} + \dInst_{\PSmA,ES},
           \label{eq:phone}\\
        Y_{\MI,ES}
		&=
		\alpha_0+
		\alpha_1\bigl\{
		f_{\PGA}\bigl(\Rh_{ES}\bigr)+\dSS_S+\dB_E+\dW_{\PGA,ES}
		\bigr\}
		+\dInst_{\MI,ES}. \label{eq:felt}   
    \end{align}

    Terms $f_k\bigl(\Rh_{ES}\bigr)$ describe an isotropic radial decay of the ground acceleration with respect to the earthquake hypocentre. Following the magnitude and distance scaling used in standard ground motion models \citep{bindi2011,iervolino2024}, we assume 
    \begin{align*}
    f_k\bigl(\Rh_{ES}\bigr) = \beta_{0,k} + \beta_{1,k}M_E + \bigl(\beta_{2,k}+\beta_{3,k}M_E\bigr)\log_{10}\Rh_{ES} + \beta_{4,k}\Rh_{ES}, 
    \end{align*} 
    where $\bm\beta_k = (\beta_{0,k}, \beta_{1,k}, \beta_{2,k}, \beta_{3,k}, \beta_{4,k})^\top$ is the vector of regression coefficients for acceleration type $k\in\{\PGA,\PSmA\}$. The coefficients $\bm\beta_k$ are common to all earthquakes, so that the information is pooled.
    
    $\dSS_S$ is the site-to-site term, $\dB_E$ is the between-event term, $\dW_{\PGA,ES}$ and  $\dW_{\PSmA,ES}$ are cross-correlated within-event terms while $\dInst_{\PGA,ES}$, $\dInst_{\PSmA,ES}$ and $\dInst_{\MI,ES}$ are error terms. Their distributions are specified in Section~\ref{sec:random}. 

    Since $\dSS_S$ is independent of the earthquake $E$, we refer to it as the \emph{site amplification term}, as it is intended to capture the influence of local soil conditions on the acceleration recorded at site $S$.

    Parameters $\gS$ and $\gB$ are the loadings of the site-to-site and between-event terms, respectively. They allow the contribution of $\dSS_S$ and $\dB_E$ to be different on PGA and PSmA.
    
    Equation \eqref{eq:felt} describes the relationship between MI and the logarithm of the PGA. This relationship is linear \citep{atkinson2007,faenza2010,worden2012} with parameters $\alpha_0$ and $\alpha_1$.

    Model \eqref{eq:station}-\eqref{eq:felt} achieves data fusion through the cross-correlation between the random terms $\dW_{\PGA,ES}$ and $\dW_{\PSmA,ES}$, which are jointly informed by all three datasets.
   
	\subsubsection{Random components}\label{sec:random}

    We here detail the random components of the tri-variate model. Let $D_{S,S'}$ denote the great-circle distance between two sites $S$ and $S'$, and let
	\begin{equation}\label{eq:matern}
	\M(D_{S,S'};\theta)=\left(1+\frac{D_{S,S'}}{\theta}\right)\exp\left(-\frac{D_{S,S'}}{\theta}\right)
	\end{equation}
	denote the Mat\'ern correlation function with smoothness parameter $3/2$, where $\theta$ is the range parameter \citep{stein1999}; the higher $\theta$, the stronger the spatial correlation. With this parametrisation, the correlation is approximately $0.74$ at distance $\theta$ and $0.05$ at distance $4.7\theta$.

	We assume that $\dSS_S$ is a zero-mean Gaussian process with covariance function
	\[
	\Cov\bigl(\dSS_S,\dSS_{S'}\bigr)
	=
	\vS\,\M(D_{S,S'};\thS),
	\]
	where $\vS$ is the site variance and $\thS$ is the corresponding range parameter. 
    
    The between-event term is assumed to be
	\[
	\dB_E\sim N(0,\tau^2),
	\qquad E=1,\ldots,N,
	\]
	where $\tau^2$ is the between-event variance.

	For each earthquake $E$, the vector $\dW_{ES}=(\dW_{\PGA,ES},\dW_{\PSmA,ES})^\top$ is assumed to be a zero-mean bivariate Gaussian process with matrix spatial covariance function ${V}\,\M(D_{S,S'};\thW)$, where
	\[
	{V}=
	\begin{bmatrix}
		v^2_{\PGA} & \rho v_{\PGA}v_{\PSmA}\\
		\rho v_{\PGA}v_{\PSmA} & v^2_{\PSmA}
	\end{bmatrix}.
	\]
	Here, $v^2_{\PGA}$ and $v^2_{\PSmA}$ are the within-event variances of the station and smartphone fields, $\thW$ is their common range parameter, and $\rho$ is their correlation at a common site. This specification is an intrinsic coregionalisation model \citep{wackernagel2003,gneiting2010}, with $|\rho|<1$. It allows the two datasets to have different within-event spatial effects while retaining dependence between them. The parameters ${V}$ and $\thW$ are common to all earthquakes.
    
    The error terms are distributed as follows:
    
	  \begin{align}
		\dInst_{\PGA,ES} &\sim  N\bigl(0,\phi^2_{\PGA}\bigr), \label{eq:error1}\\
        \dInst_{\PSmA,ES} &\sim N\bigl(0,\phi^2_{\PSmA}/n_{\PSmA,ES}\bigr),\label{eq:error2}\\
        \dInst_{\MI,ES} &\sim N\bigl(0,\phi^2_{\MI}/n_{\MI,ES}\bigr) \label{eq:error3}.
	\end{align}
	
    Two parameters are fixed rather than estimated. The station measurement error is negligible, since the instrumental noise of a station accelerometer is several orders of magnitude below the recorded PGA. We therefore fix $\phi^2_{\PGA}=10^{-4}$ in $\log_{10}$ units, a small positive value that keeps the covariance matrices well conditioned when two sites are very close. The range of the site amplification term $\dSS_S$ is fixed at $\thS=0.45$~km, because for a Mat\'ern field observed on a bounded domain the variance and the range are only weakly identifiable separately \citep{stein1999,zhang2004inconsistent}. This value maximises the profile likelihood of the model with PGA only (Section~\ref{app:profile}), and the sensitivity of the results to this choice is assessed in Section~\ref{app:sensitivity}. All the other parameters are estimated.

    We further assume that $\dSS_S$, $\dB_E$ and the error terms are independent.

    \subsection{Model variants}\label{sec:variants}
    To assess the contribution of each dataset and of the site amplification term $\dSS_S$, we consider six variants of the model \eqref{eq:station}--\eqref{eq:felt}. Model variants labelled \mdl{1DS}, \mdl{2DS} and \mdl{3DS} use, respectively, PGA, PGA and PSmA, and all three datasets; the suffix \mdl{+S2S} indicates the inclusion of the site amplification term. Table~\ref{tab:variants} lists the variants, the datasets used in each variant and the variant parameters.

    \begin{table}[htbp]
    	\centering
    	\caption{Datasets and estimated parameters of the six model variants. In the column of the estimated parameters, ``those of'' a variant means all the parameters of that variant.}
    	\label{tab:variants}
    	\small
    	\begin{tabular}{lllr}
    		\toprule
    		Model variant & Datasets & Estimated parameters & Number of parameters\\
    		\midrule
    		\mdl{1DS}     & PGA           & $\bm\beta_{\PGA}$, $v^2_{\PGA}$, $\thW$, $\tau^2$ & 8\\
    		\mdl{1DS+S2S} & PGA           & those of \mdl{1DS} and $\vS$ & 9\\
    		\mdl{2DS}     & PGA, PSmA     & those of \mdl{1DS} and $\bm\beta_{\PSmA}$, $v^2_{\PSmA}$, $\rho$, $\phi^2_{\PSmA}$, $\gB$ & 17\\
    		\mdl{2DS+S2S} & PGA, PSmA     & those of \mdl{2DS} and $\gS$, $\vS$ & 19\\
    		\mdl{3DS}     & PGA, PSmA, MI & those of \mdl{2DS} and $\alpha_0$, $\alpha_1$, $\phi^2_{\MI}$ & 20\\
    		\mdl{3DS+S2S} & PGA, PSmA, MI & those of \mdl{3DS} and $\gS$, $\vS$ & 22\\
    		\bottomrule
    	\end{tabular}
    \end{table}

    \section{Model estimation}\label{sec:estimation}
	\subsection{Maximum likelihood estimation}

	Let $\Psi$ denote the vector of the unknown model parameters, listed in Table~\ref{tab:variants} for each variant. For earthquake $E$, we stack its observations in the vector $\bm y_E$, which contains the $\log_{10}$ PGA station measurements, the $\log_{10}$ PSmA of the PSmA cells and the mean intensities of the MI cells, and we denote by $\D=\{\bm y_1,\ldots,\bm y_N\}$ the observations of the whole catalogue. Let $\mathcal S=\{S_1,\ldots,S_{N_S}\}$ be the set of the sites observed in at least one earthquake, that is, the station sites and the centres of the cells, and let $\bdSS=(\dSS_{S_1},\ldots,\dSS_{S_{N_S}})^\top$ be the site amplifications at these sites.

	Equations \eqref{eq:station}--\eqref{eq:felt} are linear in the random components. Conditionally on $\bdSS$, the between-event term, the within-event terms and the errors of earthquake $E$ are Gaussian with mean zero, so that
	\begin{equation}\label{eq:condmodel-main}
		\bm y_E\mid\bdSS\sim N\bigl(\bm\mu_E+{Z}_E\bdSS,\;\varSigma_E\bigr),
		\qquad E=1,\ldots,N.
	\end{equation}
	For an observation at site $S$, the corresponding entry of $\bm\mu_E$ is $f_{\PGA}(\Rh_{ES})$, $f_{\PSmA}(\Rh_{ES})$ or $\alpha_0+\alpha_1f_{\PGA}(\Rh_{ES})$, and the entry of ${Z}_E\bdSS$ is $\dSS_S$, $\gS\,\dSS_S$ or $\alpha_1\dSS_S$, for a PGA measurement, a PSmA cell and an MI cell, respectively. The matrix $\varSigma_E$ is the covariance matrix of the remaining terms of \eqref{eq:station}--\eqref{eq:felt}, namely $\dB_E$, the within-event terms $\dW$ and the errors $\dInst$, and follows from the covariance functions of Section~\ref{sec:random}; its expression is given in Section~\ref{app:condmodel}. Since these terms are independent across earthquakes, $\bm y_1,\ldots,\bm y_N$ are independent conditionally on $\bdSS$. They are not independent marginally, because the same site amplification term enters all of them.

	The parameters are estimated by maximising the log-likelihood
	\begin{equation}\label{eq:loglik-main}
		\mathcal L(\Psi)=\log\int\prod_{E=1}^N p\bigl(\bm y_E\mid\bdSS;\Psi\bigr)\,p\bigl(\bdSS;\Psi\bigr)\,d\bdSS,
	\end{equation}
	where $p(\bm y_E\mid\bdSS;\Psi)$ is the Gaussian density of \eqref{eq:condmodel-main} and $p(\bdSS;\Psi)$ is the density of $\bdSS\sim N(\bm 0,\vS\CS)$, with $(\CS)_{kl}=\M(D_{S_k,S_l};\thS)$ up to a small numerical regularisation (Section~\ref{app:random}). The integral has a closed form, but the resulting covariance matrix couples all the observations of the catalogue. We therefore maximise \eqref{eq:loglik-main} with an expectation--conditional maximisation (ECM) algorithm \citep{dempster1977,meng1993}, which treats $\bdSS$ as missing data.
    Each iteration then factorises only the covariance matrix $\varSigma_E$ of each earthquake and one matrix of the size of $\bdSS$, instead of the covariance matrix of all the observations of the catalogue (Section~\ref{app:em}).

    \subsection{Parameter and latent variable estimates}
    \subsubsection{Model parameters}

\begin{figure}[htbp]
    	\centering
    	\includegraphics[width=\textwidth]{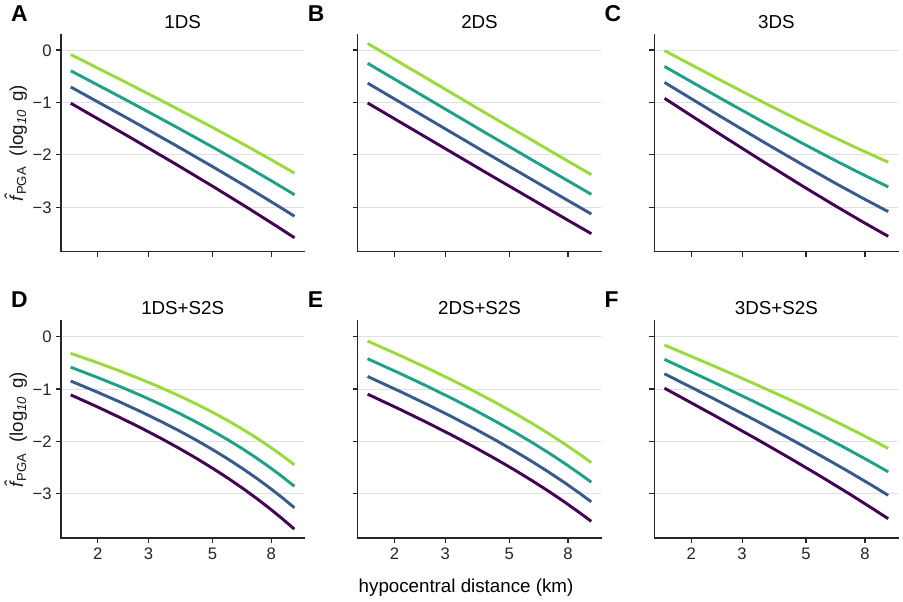}
    	\caption{Estimated isotropic decay $\hat f_{\PGA}$ ($\log_{10}$ units of g) as a function of the hypocentral distance, for $M_E=3$ (darkest line), $3.5$, $4$ and $4.5$ (lightest line), under \textbf{A} \mdl{1DS}, \textbf{B} \mdl{2DS}, \textbf{C} \mdl{3DS}, \textbf{D} \mdl{1DS+S2S}, \textbf{E} \mdl{2DS+S2S} and \textbf{F} \mdl{3DS+S2S}. The distances span the central 98\% of the station records ($1.6$--$9.5$~km).}
    	\label{fig:decay}
    \end{figure}

    For all model variants, the maximum likelihood estimate of model parameters are summarised in Table~\ref{tab:params}. Figure~\ref{fig:decay} shows the estimated isotropic decay $\hat f_{\PGA}$ as a function of the hypocentral distance and four magnitudes. As expected, the predicted PGA decreases monotonically with distance and increases with magnitude. The curves for different magnitudes are nearly parallel and the decays are similar across the models. 

    The estimated standard deviation $\hat\tau$ of the between-event term varies between $0.22$ and $0.24$ across the six model variants, and the estimated within-event range $\hat\theta_{\mathrm W}$ varies between $0.35$ and $0.46$~km. The latter is shorter than or comparable to the fixed range of the site amplification term. This can be explained by the role of $\dW_{\PGA,ES}$ in the model. Since the station measurement error is fixed at a negligible value, $\dW_{\PGA,ES}$ has to account for the spatial variation specific to each earthquake, also when this variation occurs over short distances.

    To see how the inclusion of the different datasets affects the site amplification term $\dSS_S$, consider its estimated standard deviation $\hat v_{\mathrm{S2S}}$. This estimate is $0.29$ when only PGA is used, increases to $0.38$ when PSmA is added, and decreases to $0.30$ when MI reports are also included. These results suggest that the site amplification term accounts for part of the information that comes with the smartphone observations. The MI reports provide information on the same field through the station-scale relation in ~\eqref{eq:felt}. When this information is included, the estimated standard deviation is again close to the value obtained using only stations. Conversely, the standard deviation of the station within-event term $\dW_{\PGA,ES}$, $\hat v_{\PGA}$, is between $0.38$ and $0.40$ without the site amplification term and between $0.26$ and $0.28$ with it, since part of the variation attributed to the within-event term in the models without $\dSS_S$ is persistent across earthquakes.

    The PSmA-specific parameters are similar across the four models with PSmA. The standard deviation of the PSmA within-event term $\hat v_{\PSmA}$ is between $0.15$ and $0.17$, and its estimated correlation $\hat\rho$ with the station within-event term ranges between $0.59$ and $0.72$, suggesting that PSmA carry information on the earthquake-specific spatial variation. The standard deviation of the error of a single PSmA measurement, $\hat\phi_{\PSmA}$, is between $0.23$ and $0.24$.

    In all the model variants with PSmA, the loadings are smaller than one: $\hat\gamma_{\mathrm{S2S}}$ is $0.35$ in \mdl{2DS+S2S} and $0.44$ in \mdl{3DS+S2S}, and $\hat\gamma_{\mathrm B}$ varies between $0.71$ and $0.81$. A PSmA cell mean, therefore, responds to the site amplification and to the overall strength of an earthquake with a amplitude smaller than a station, as expected for devices placed inside buildings, whose readings are averaged within a cell. 

    \begin{table}[htbp]
    	\centering
    	\caption{Maximum likelihood estimate of model parameters for all variants. The variance $\phi^2_{\PGA}$ of the error term  $\dInst_{\PGA,ES}$ is fixed at $10^{-4}$ while the range $\thS$ of the site amplification term $\dSS_S$ at $0.45$~km.}
    	\label{tab:params}
    	\small
    	\begin{tabular}{lrrrrrr}
    		\toprule
    		& \mdl{1DS} & \mdl{1DS+S2S} & \mdl{2DS} & \mdl{2DS+S2S} & \mdl{3DS} & \mdl{3DS+S2S} \\
    		\midrule
    		$\beta_{0,\PGA}$ (intercept) & $-2.037$ & $-1.848$ & $-2.617$ & $-2.465$ & $-1.751$ & $-1.709$ \\
    		$\beta_{1,\PGA}$ ($M_E$) & $0.565$ & $0.450$ & $0.759$ & $0.657$ & $0.517$ & $0.458$ \\
    		$\beta_{2,\PGA}$ ($\log_{10}\Rh_{ES}$) & $-3.827$ & $-3.047$ & $-3.244$ & $-2.483$ & $-4.996$ & $-4.177$ \\
    		$\beta_{3,\PGA}$ ($M_E\log_{10}\Rh_{ES}$) & $0.262$ & $0.375$ & $-0.008$ & $0.093$ & $0.434$ & $0.444$ \\
    		$\beta_{4,\PGA}$ ($\Rh_{ES}$) & $-0.026$ & $-0.134$ & $0.005$ & $-0.090$ & $0.029$ & $-0.036$ \\
    		\addlinespace[6pt]
    		$\beta_{0,\PSmA}$ (intercept) & -- & -- & $-3.660$ & $-3.434$ & $-3.551$ & $-3.400$ \\
    		$\beta_{1,\PSmA}$ ($M_E$) & -- & -- & $0.923$ & $0.848$ & $0.890$ & $0.840$ \\
    		$\beta_{2,\PSmA}$ ($\log_{10}\Rh_{ES}$) & -- & -- & $0.701$ & $0.626$ & $0.616$ & $0.603$ \\
    		$\beta_{3,\PSmA}$ ($M_E\log_{10}\Rh_{ES}$) & -- & -- & $-0.745$ & $-0.620$ & $-0.716$ & $-0.629$ \\
    		$\beta_{4,\PSmA}$ ($\Rh_{ES}$) & -- & -- & $0.009$ & $-0.032$ & $0.007$ & $-0.024$ \\
    		\addlinespace[6pt]
    		$\tau$                     & $0.222$ & $0.240$ & $0.215$ & $0.225$ & $0.240$ & $0.237$ \\
    		$\thW$ (km) & $0.393$ & $0.352$ & $0.462$ & $0.445$ & $0.461$ & $0.463$ \\
    		$v_{\mathrm{S2S}}$                & -- & $0.292$ & -- & $0.376$ & -- & $0.295$ \\
    		$v_{\PGA}$           & $0.382$ & $0.255$ & $0.397$ & $0.273$ & $0.389$ & $0.277$ \\
    		$v_{\PSmA}$          & -- & -- & $0.167$ & $0.146$ & $0.169$ & $0.149$ \\
    		$\rho$ & -- & -- & $0.692$ & $0.724$ & $0.595$ & $0.586$ \\
    		$\phi_{\PSmA}$             & -- & -- & $0.239$ & $0.232$ & $0.239$ & $0.233$ \\
    		$\gS$ & -- & -- & -- & $0.348$ & -- & $0.443$ \\
    		$\gB$                      & -- & -- & $0.808$ & $0.781$ & $0.708$ & $0.722$ \\
    		$\alpha_0$                 & -- & -- & -- & -- & $4.805$ & $4.876$ \\
    		$\alpha_1$                 & -- & -- & -- & -- & $0.512$ & $0.546$ \\
    		$\phi_{\MI}$               & -- & -- & -- & -- & $0.817$ & $0.838$ \\
    		\addlinespace[6pt]
    		log-likelihood & $-302.8$ & $-38.0$ & $-503.0$ & $-171.6$ & $-873.0$ & $-548.6$ \\
    		observations               & 901 & 901 & 5096 & 5096 & 6246 & 6246 \\
    		\bottomrule
    	\end{tabular}
    \end{table}
    
    For the intensity slope, we obtain $\hat\alpha_1=0.51$ in \mdl{3DS} and $\hat\alpha_1=0.55$ in \mdl{3DS+S2S}, in intensity units per $\log_{10}$ unit of PGA. These values are smaller than the slopes of published conversion equations, $2.58$ in \citet{faenza2010} and, for the PGA levels observed here, $1.55$ in \citet{worden2012}. These equations were derived from earthquakes in Italy and California, covering wider ranges of magnitude and distance than the small, shallow volcanic earthquakes and the short distances considered here, and with intensities obtained from macroseismic surveys \citep{faenza2010} or from online questionnaires \citep{worden2012}, rather than from EQN MI reports. Within the range of PGA observed in the 34 earthquakes, however, the predicted intensities are consistent with those of the published equations (see Table~\ref{tab:gmice}).
    
    \begin{table}[htbp]
    	\centering
    	\caption{Mean intensity predicted at selected PGA levels by the fitted relation $\alpha_0+\alpha_1\log_{10}\mathrm{PGA}$ of \mdl{3DS} and \mdl{3DS+S2S}, and by the conversion equations of \citet{worden2012} and \citet{faenza2010}.}
    	\label{tab:gmice}
    	\small
    	\begin{tabular}{rrrrr}
    		\toprule
    		PGA (\% of g) & \mdl{3DS} & \mdl{3DS+S2S} & \citet{worden2012} & \citet{faenza2010} \\
    		\midrule
    		$0.5$ & $3.6$ & $3.6$ & $2.9$ & $3.5$ \\
    		$1$   & $3.8$ & $3.8$ & $3.3$ & $4.2$ \\
    		$2$   & $3.9$ & $3.9$ & $3.8$ & $5.0$ \\
    		$3$   & $4.0$ & $4.0$ & $4.1$ & $5.5$ \\
    		$4$   & $4.1$ & $4.1$ & $4.3$ & $5.8$ \\
    		\bottomrule
    	\end{tabular}
    \end{table}
    The maximised log-likelihoods in Table~\ref{tab:params} can be compared only between models fitted to the same datasets. For the PGA-only models, the site amplification term increases the log-likelihood from $-302.8$ to $-38.0$, indicating strong, persistent amplification at the station sites. The same pattern is observed across all the model variants estimated with the same datasets. 
    
    \subsubsection{Site amplification maps}
\begin{figure}[htbp]
    	\centering
    	\includegraphics[width=\textwidth]{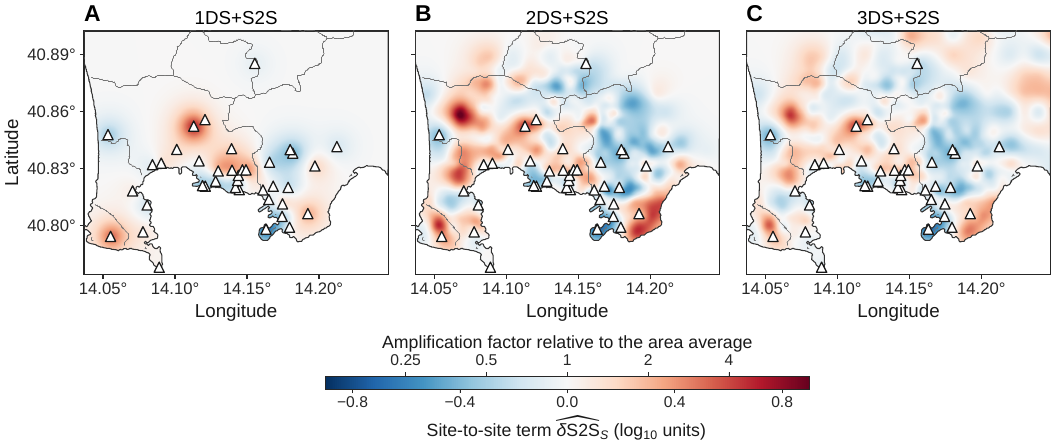}
    	\caption{Conditional mean of the site amplification term $\hdSS_S$, predicted by Kriging on the land grid (Section~\ref{app:pred-s2s}), under \textbf{A} \mdl{1DS+S2S} (PGA only), \textbf{B} \mdl{2DS+S2S} (PGA and PSmA) and \textbf{C} \mdl{3DS+S2S} (PGA, PSmA and MI reports). The colour scale is common to the three maps: the values below the colourbar are $\hdSS_S$ in $\log_{10}$ units, and the values above it are the corresponding amplification factors $10^{\hdSS_S}$, relative to the average of the area. Values beyond $\pm0.9$ (less than 0.1\% of the area in \textbf{B}) are shown with the end colours. Triangles indicate the locations of the stations.}
    	\label{fig:fields}
    \end{figure}

    We next compare the spatial patterns of the site amplification term. Figure~\ref{fig:fields} shows its conditional mean, obtained by Kriging (Section~\ref{app:pred-s2s}), for each of the three model variants that include $\dSS_S$. The two variants using PSmA give similar spatial patterns, with pixel-to-pixel correlation of $0.91$. The correlations with the field based on PGA alone are smaller, ranging from $0.55$ to $0.58$. Hence, adding PSmA affects both the amplitude and the spatial pattern of the estimated $\dSS_S$. 
    
    \FloatBarrier
    \subsubsection{Between-event term}\label{sec:eventterms}
    
    The between-event term $\dB_E$ describes how much earthquake $E$ shakes the whole area more or less than predicted by the isotropic decay $\hat f_{\PGA}$ given magnitude and hypocentre.
    The predicted between-event terms also provide a diagnostic of the isotropic decay $f_{\PGA}$. If its magnitude scaling were inadequate, $\widehat{\dB}_E$ would depend on $M_E$; if the regression coefficients changed during the two and a half years of unrest covered by the 34 earthquakes, $\widehat{\dB}_E$ would drift over time. In both cases the GMF, which sets $\dB_E$ to zero, would be biased for some earthquakes. We check both properties as follows.

    The between-event term $\dB_E$ is a random effect that is integrated out of the likelihood, and only its variance $\tau^2$ is estimated. After model estimation, $\dB_E$ is predicted by its conditional expectation given the data, which depends on the observations of earthquake $E$ through their residuals,
    \[
    \widehat{\dB}_E
    =
    \mathbb E_{\hat\Psi}\bigl(\dB_E\mid\D\bigr)
    =
    \hat\tau^2\,\bm\ell_E^{\mathrm B\top}\varSigma_E^{-1}\bm u_E,
    \qquad
    \mathbb V_{\hat\Psi}\bigl(\dB_E\mid\D\bigr)
    =
    \hat\tau^2-\hat\tau^4\,\bm\ell_E^{\mathrm B\top}\varSigma_E^{-1}\bm\ell^{\mathrm B}_E,
    \]
    where $\bm u_E$ contains the residuals of the observations of earthquake $E$, that is, the observations minus their estimated isotropic decay and site amplification term, and $\bm\ell^{\mathrm B}_E$ contains the loadings of the between-event term (Section~\ref{app:model}).
    
\begin{figure}[htbp]
    	\centering
    	\includegraphics[width=\textwidth]{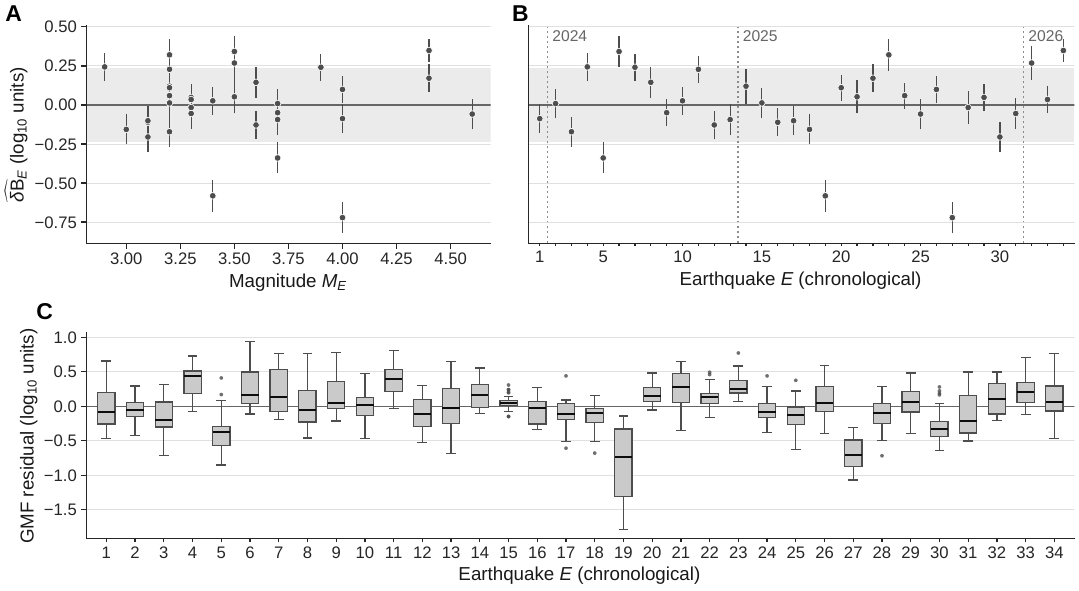}
    	\caption{Between-event terms and GMF residuals under \mdl{3DS+S2S}. \textbf{A} Predicted $\widehat{\dB}_E$ for the 34 earthquakes as a function of magnitude, with $\pm1.96$ conditional standard deviations; the grey band is $\pm\hat\tau$. \textbf{B} The same term in chronological order, numbered as in Table~\ref{tab:catalogue}; dashed lines mark the first earthquake of each year. \textbf{C} GMF residuals at the stations for each earthquake, in chronological order; boxes span the interquartile range, lines indicate the median, and whiskers extend to 1.5 times the interquartile range.}
    	\label{fig:eventterm}
    \end{figure}

    We test the null hypothesis that $\widehat{\dB}_E$ is independent of the magnitude and of the chronological order of the earthquakes with the distance correlation test \citep{szekely2007}, which detects any form of dependence, with $p$-values obtained from 20\,000 permutations. The predicted between-event terms show no systematic pattern. For \mdl{3DS+S2S}, their standard deviation across earthquakes is $0.235$, consistent with $\hat\tau=0.237$, and we find no evidence that they depend on magnitude (distance correlation $0.24$, $p=0.81$) or on time (distance correlation $0.23$, $p=0.89$; Figure~\ref{fig:eventterm}). The same holds for \mdl{1DS+S2S} and \mdl{2DS+S2S} ($p\geq0.74$; Figure~\ref{fig:supp-eventterm}), and for the dispersion of the station residuals within an earthquake (Figure~\ref{fig:supp-resid-m}). Hence, there is no indication that the magnitude scaling of $f_{\PGA}$ is inadequate, or that the between-event term drifts over the sequence.
    
    Figure~\ref{fig:eventterm}C shows, for each earthquake, the residuals of the GMF at the stations, that is, the differences between the observed $\log_{10}$ PGA and the GMF given by \eqref{eq:GMF_prediction}. If the GMF were unbiased for each earthquake, these residuals would be centred on zero. Instead, the residuals of an earthquake share a common shift, which is close to the predicted between-event term: the correlation between the mean residual of each earthquake and $\widehat{\dB}_E$ is $0.91$. A large part of the error of the GMF is therefore common to all the sites of the earthquake.

\FloatBarrier
    \section{Spatial prediction}\label{sec:prediction}
   
    The model supports two prediction modes. In the offline mode, it generates the GMF for an earthquake with a hypothetical magnitude and hypocentre. In the online mode, it generates ShakeMaps of the PGA and MI by combining information from past earthquakes with observations available for the ongoing event.

    \subsection{Ground motion field prediction}\label{sec:gmf}
    \label{sec:gmf-shakemap}
    
    GMF prediction is based on the following equation
    \begin{equation}
        \log_{10}\bigl[\widehat Y^{\mathrm{GMF}}_{\PGA,ES}\bigr] = \hat f_{\PGA}\bigl(\Rh_{ES}\bigr) + \hdSS_S, \label{eq:GMF_prediction}
    \end{equation}
    where $\hat f_{\PGA}(\Rh_{ES}\bigr) $ is the isotropic decay for a given magnitude and hypocentre, while $\hdSS_S$ is the site amplification term estimated from previous earthquakes and predicted at any site by Kriging (Section~\ref{app:pred-s2s}). The resulting field is obtained by evaluating \eqref{eq:GMF_prediction} over a regular grid of pixels.
    
    \subsection{ShakeMap prediction}\label{sec:shakemap}
    The ShakeMap consists of the prediction of the latent ground motion field, given by the terms in~\eqref{eq:station} excluding the error term, additionally using the observations collected during earthquake $E$. Let $\D_E$ denote the PGA, PSmA and MI observations of earthquake $E$ available for prediction. These observations provide information on the realised $\dB_E$ and $\dW_{\PGA,ES}$, leading to the following prediction:
    \begin{equation}\label{eq:shakemap}
        \log_{10}\bigl[\widehat Y^{\mathrm{SM}}_{\PGA,ES}\bigr] = \hat f_{\PGA}\bigl(\Rh_{ES}\bigr) + \hdSS_S + \mathbb E_{\hat \Psi } \bigl(\dB_E + \dW_{\PGA,ES} \mid \D_E\bigr), 
    \end{equation}
    where $\mathbb E_{\Psi}$ denotes the expected value operator keeping the parameter set $\Psi$ fixed, and $\hat\Psi$ denotes the estimates of the model parameters set $\Psi$ (Section~\ref{sec:estimation}). 
    
    The site amplification term $\dSS_S$ is treated as known and held fixed at its estimate $\hdSS_S$, without propagating its estimation uncertainty into the ShakeMap (Section~\ref{sec:conclusions}). Under this assumption, \eqref{eq:shakemap} can be viewed as an \textit{online} update of GMF~\eqref{eq:GMF_prediction}, using observations of earthquake $E$ to capture its specific ground-motion deviations. In particular, the conditional expectation in~\eqref{eq:shakemap} is a Kriging predictor (Section~\ref{sec:predictors} and Section~\ref{app:pred}). Systematic shifts in the residual mean of the event $E$ inform the between-event term $\dB_E$, whereas spatially correlated residuals near $S$ inform the within-event term $\dW_{\PGA,ES}$. Smartphone observations contribute through their dependence on the station ground-motion components, while MI reports contribute through their linear relationship with the latent ground motion. 

    \subsection{Intensity map prediction}\label{sec:intensity-map}

    Since the felt-report error has zero mean, the intensity prediction at site $S$ for earthquake $E$ follows directly from the ShakeMap predictor~\eqref{eq:shakemap}:
    \begin{equation}\label{eq:intensity_prediction}
        \widehat Y^{\mathrm{IM}}_{\MI,ES}
        =
        \hat\alpha_0
        +
        \hat\alpha_1
        \log_{10}\bigl[
            \widehat Y^{\mathrm{SM}}_{\PGA,ES}
        \bigr].
    \end{equation}
    The resulting map represents the predicted mean intensity on the Mercalli scale used by the EQN app, conditional on the observations available for earthquake $E$ and with the site amplification term held fixed at its estimate.

    \begin{figure}[htbp]
        \centering
        \includegraphics[width=\textwidth]{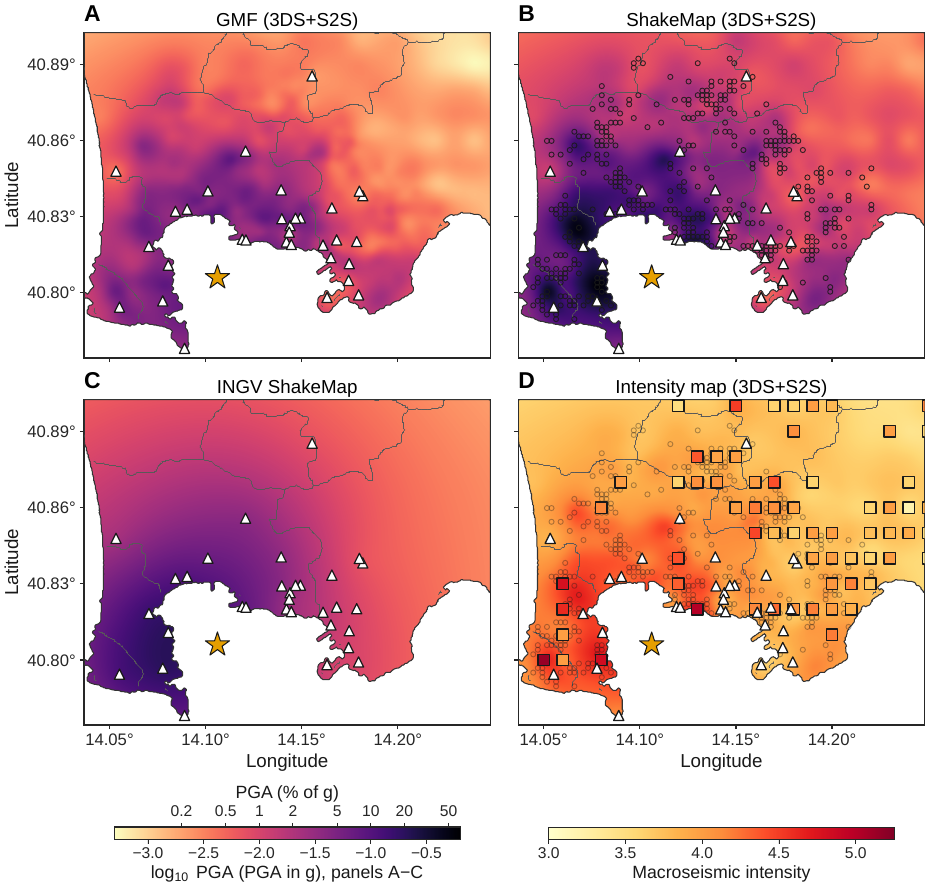}
        \caption{Maps for the Md $4.4$ earthquake of 21 May 2026. \textbf{A} Predicted GMF and \textbf{B} ShakeMap of PGA conditioned on the station records, PSmA cells and MI cells of the earthquake, from \mdl{3DS+S2S} estimated on the 33 earthquakes that preceded it. \textbf{C} ShakeMap published by INGV (version 8), based on the station records. \textbf{D} Intensity ShakeMap obtained from \textbf{B}; squares indicate the 71 MI cells, coloured by their observed mean intensity. The PGA colour scale is common to \textbf{A}--\textbf{C}: below the colourbar the values are in $\log_{10}$ units of g, above it in percent of g. Triangles indicate the 32 stations, which are not used in \textbf{A}; the star indicates the epicentre and circles the PSmA cells.}
        \label{fig:example}
    \end{figure}

    \subsection{Maps for the Md 4.4 earthquake of 21 May 2026}\label{sec:operational}
    We produce GMF, ShakeMap and an intensity map for the Md 4.4 earthquake occurred on May 21, 2026 at a depth of 3.13 km. The event is the last in order of time within our dataset of 34 events and one with a relatively high magnitude.
    For this event 32 PGAs, 544 PSmAs and 1057 MI reports are available. PSmAs and MI reports are averaged into 398 and 71 cells, respectively.
    
    We use model variant \mdl{3DS+S2S}. As it would be in operation, the model is estimated on the 33 earthquakes that preceded it.

    Figure~\ref{fig:example}A shows the GMF, that is, the expected PGA for an earthquake of such magnitude, epicentre and depth. The GMF is only informed by the estimated isotropic decay $\hat{f}_{\PGA}$ and by the estimated site effect term $\hdSS_S$.
    Figures~\ref{fig:example}B and~\ref{fig:example}D show instead the ShakeMap and the intensity map obtained by conditioning on the observations collected for the specific earthquake. Once the model is estimated, producing the ShakeMap and the intensity map does not require re-estimating the parameters or the site amplification term: it only requires solving a linear system whose size is the number of observations of the earthquake (Section~\ref{app:pred}). These operations can be readily repeated as new PGAs, PSmAs or MI reports become available.

    For comparison, Figure~\ref{fig:example}C shows the ShakeMap (version 8) published by INGV \citep{michelini2020}, which is based on PGAs only and on a ground motion model. This latest version was produced on 8 September 2026, whereas the first version was released 33 minutes after the earthquake. Both ShakeMaps place the strongest shaking west of the epicentre, around Bacoli and Pozzuoli, while our map shows more spatial detail, which comes from the site amplification term and from the crowdsourced observations. The largest differences are in the eastern part of the area, towards Naples, where our ShakeMap gives higher PGA than the INGV ShakeMap, by about $0.2$ in $\log_{10}$ units (a factor of about $1.6$). When our model is conditioned on the PGAs only, it gives values close to those of the INGV ShakeMap in this area, so that the difference comes from the PSmA and MI observations, which are dense there.

    \FloatBarrier
    
	\section{Assessing the role of citizen data}\label{sec:validation}

    This section assesses how much the citizen data, that is, PSmAs and MI reports, improve the GMF and the ShakeMap of PGA, and in which conditions. We use the station PGAs as the ground truth: we hide some station records from the model, predict them with each of the six model variants of Section~\ref{sec:variants}, and compare the prediction errors. Since two variants that differ by a single component are compared on the same records, the difference between their errors measures the contribution of that component. Intensity maps are not considered here, and their validation is reported in Section~\ref{app:intensity}.

	\subsection{Validation design}\label{sec:holdout}\label{sec:predictors}

    Each of the 901 PGA records of Section~\ref{sec:pga} is a pair $(E,S)$, where $E$ is an earthquake and $S$ is the site of a station that recorded it.
    We predict every record with both the GMF and the ShakeMap, using a model that has never seen it, as in the practical use of the model: the model is estimated on other earthquakes, and the PGA is predicted at a site where it is not observed, possibly far from the nearest station.
    
    We call $(E,S)$ the \textit{held-out record} and the station at $S$ the \textit{target station}. Given an exclusion radius $R$, the held-out record is predicted in four steps:
    \begin{enumerate}
    	\item \emph{Remove the nearby stations.} The PGAs of the target station and of all the stations within a distance $R$ of $S$ are removed, for all the earthquakes.
    	\item \emph{Remove the earthquake.} All the observations of earthquake $E$, namely its PGAs, PSmAs and MI reports, are removed.
    	\item \emph{Estimate the model} on the remaining data, that is, on the other 33 earthquakes without the stations within distance $R$ of $S$. We denote the resulting estimates by $\hat\Psi^{(-E)}$.
    	\item \emph{Predict the held-out record} with the GMF \eqref{eq:GMF_prediction} and with the ShakeMap \eqref{eq:shakemap}, using $\hat\Psi^{(-E)}$ in place of $\hat\Psi$. The GMF uses only the magnitude and the hypocentre of $E$. The ShakeMap also uses $\D_E$, the observations of $E$ that were not removed in step~(a): the PGAs of the stations outside the radius and, depending on the model variant, the PSmA and MI cells of $E$.
    \end{enumerate}
    Step~(a) controls how far the target is from the nearest station used by the model, and step~(b) ensures that no observation of $E$ is used to estimate the model that predicts it, as for a new earthquake. For each held-out record, the prediction error is the difference between the observed $\log_{10}$ PGA and its prediction.
    Since the data removed in steps~(a) and~(b) depend on the held-out record, the model is estimated again for every record, so that each model variant is estimated 901 times for each radius (Section~\ref{app:fold}).

    We consider five exclusion radii, summarised in Table~\ref{tab:radii}. When $R=0$, only the target station is removed, and the median distance to the nearest remaining station is $0.73$~km, the typical station spacing of the actual network. For $R=0.5$ and $1$~km, approximately one and two times the range of the site amplification term, the median distance increases to $0.77$ and $1.25$~km. We also consider $R=1.5$ and $3$~km, which we call stress tests: the remaining stations are then substantially farther from the target than the ranges of the spatial components of the model ($\thW, \thS < 0.47$~km), and provide very limited information on them at the target. These settings mimic increasingly sparse station networks, in which crowdsourced data are expected to be particularly valuable.

    \begin{table}[H]
    	\centering
    	\caption{Exclusion radii of the validation. For each radius $R$, the second and third columns give the number of stations removed in step~(a), including the target station (median and maximum over the 39 target stations); the last column gives the distance between the target and the nearest remaining station (median over the 901 held-out records).}
    	\label{tab:radii}
    	\small
    	\begin{tabular}{rrrr}
    		\toprule
    		& \multicolumn{2}{c}{Stations removed} & Median distance to the \\
    		\cmidrule(lr){2-3}
    		$R$ (km) & median & maximum & nearest remaining station (km) \\
    		\midrule
    		0   & 1  & 1  & 0.73 \\
    		0.5 & 1  & 4  & 0.77 \\
    		1   & 2  & 7  & 1.25 \\
    		1.5 & 4  & 10 & 1.65 \\
    		3   & 10 & 21 & 3.21 \\
    		\bottomrule
    	\end{tabular}
    \end{table}

	\subsection{Accuracy measure and comparisons}\label{sec:test}

    For a model variant $A$, an exclusion radius $R$ and a type of prediction (GMF or ShakeMap), the 901 prediction errors are summarised by the root mean squared error (RMSE) on the $\log_{10}$ scale,
    \[
    \mathrm{RMSE}_A(R)
    =
    \biggl\{\frac{1}{901}\sum_{(E,S)}
    \Bigl(\log_{10}\bigl[Y_{\PGA,ES}\bigr]-\log_{10}\bigl[\widehat Y^{A,R}_{\PGA,ES}\bigr]\Bigr)^2\biggr\}^{1/2},
    \]
    where the sum runs over the 901 held-out records and $\log_{10}\bigl[\widehat Y^{A,R}_{\PGA,ES}\bigr]$ is the prediction of the record $(E,S)$ obtained with variant $A$ and radius $R$.

    The contribution of a component is measured by comparing two variants that differ only by that component:
    \begin{enumerate}
    	\item \mdl{1DS+S2S} vs \mdl{1DS}: the site amplification term, when only PGAs are used;
    	\item \mdl{2DS+S2S} vs \mdl{1DS+S2S}: the PSmAs, when the site amplification term is included;
    	\item \mdl{3DS+S2S} vs \mdl{1DS+S2S}: the PSmAs and the MI reports together;
    	\item \mdl{3DS+S2S} vs \mdl{2DS+S2S}: the MI reports, in addition to PGAs and PSmAs;
    	\item \mdl{2DS} vs \mdl{1DS}: the PSmAs, without the site amplification term;
    	\item \mdl{2DS+S2S} vs \mdl{2DS}: the site amplification term, when PSmAs are also used.
    \end{enumerate}    
    Comparisons~(e) and~(f) repeat comparisons~(b) and~(a), respectively, without the site amplification term and with the PSmAs. For the GMF, a comparison measures how much a component improves the estimated isotropic decay and site amplification term, learned from past earthquakes. For the ShakeMap, it also includes the contribution of the observations of the earthquake itself.

    For two variants $A$ and $B$, we express the difference in accuracy as
    \[
    100\bigl\{\mathrm{RMSE}_A(R)/\mathrm{RMSE}_B(R)-1\bigr\},
    \]
    so that negative values favour variant $A$. Since both variants predict the same 901 records, the statistical comparisons are based on the paired differences between their squared prediction errors, with a two-way cluster-robust test \citep{cameron2011} that accounts for the dependence between records of the same station and of the same earthquake (Section~\ref{app:test}).

    \subsection{Validation Results}\label{sec:val_results}
    
\begin{figure}[H]
		\centering
		\includegraphics[width=\textwidth]{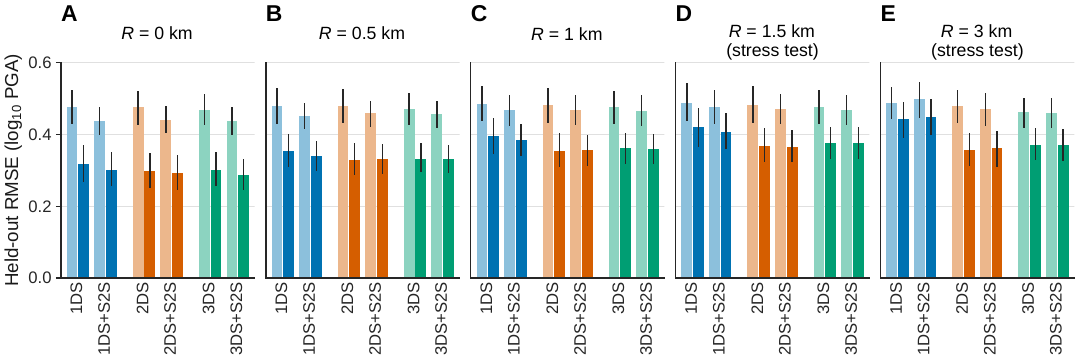}
		\caption{Held-out RMSE of the GMF (light bars) and of the ShakeMap (dark bars), which also uses the observations of the same earthquake at the stations outside the exclusion radius and, depending on the model, its PSmA and MI cells, for the six models and exclusion radii \textbf{A} $R=0$, \textbf{B} $0.5$, \textbf{C} $1$, \textbf{D} $1.5$ and \textbf{E} $3$~km; the last two radii are stress tests (Section~\ref{sec:holdout}). Error bars are 95\% bootstrap confidence intervals, obtained by resampling the held-out stations (2000 replicates).}
		\label{fig:conditioning}
	\end{figure}

\begin{figure}[htbp]
		\centering
		\includegraphics[width=\textwidth]{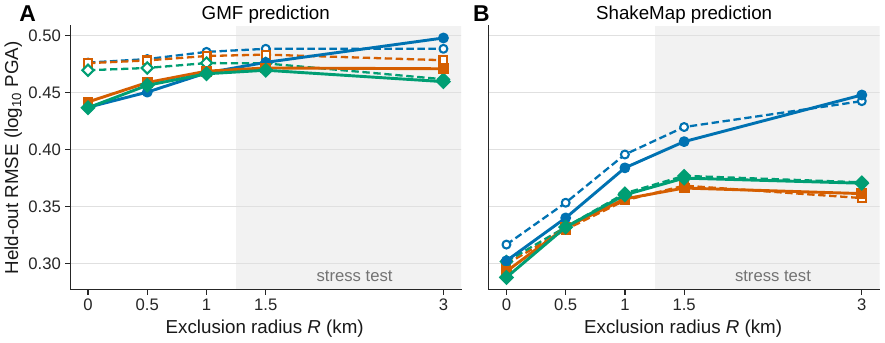}
		\caption{Held-out RMSE of \textbf{A} the GMF and \textbf{B} the ShakeMap as a function of the exclusion radius $R$. Blue, orange and green denote \mdl{1DS}, \mdl{2DS} and \mdl{3DS}, respectively; solid lines and filled markers denote models with a site amplification term, dashed lines and open markers models without one. The shaded region indicates the stress-test radii (Section~\ref{sec:holdout}).}
		\label{fig:ablation}
	\end{figure}

    In this section, we compare the model variants to assess the contribution of the datasets and of the site amplification term. We report the RMSE validation results in Figures~\ref{fig:conditioning} and~\ref{fig:ablation}, and in Table~\ref{tab:rmse} of Section~\ref{app:figures}.

    Within each model, the ShakeMap has a lower RMSE than the GMF for all the exclusion radii (Figure~\ref{fig:conditioning}). The reduction becomes smaller as the exclusion radius increases, because the stations closest to the target are removed, and the within-event term $\dW_{\PGA,ES}$, whose estimated range $\hat\theta_{\mathrm W}$ is between $0.35$ and $0.46$~km (Table~\ref{tab:params}), is then predicted from more distant observations. At $R=3$~km, the observations of the earthquake reduce the RMSE of the GMF by about $10\%$ in the models with PGA only, and by between $19\%$ and $25\%$ in the models with PSmA, a reduction that is significant at the $5\%$ level.

	The site amplification term $\dSS_S$ improves mainly the GMF: it reduces its RMSE by $8.3\%$ and $6.1\%$ at $R=0$ and $0.5$~km, respectively (both $p<0.05$; Table~\ref{tab:compare}). For the ShakeMap, the reductions are smaller, $4.5\%$ and $3.8\%$ (both $p<0.05$), they are not significant at $R=1$ and $1.5$~km, and they disappear at $R=3$~km: once the observations of the earthquake are available, they matter more than the site amplification term. The contribution of $\dSS_S$ decreases as $R$ increases, because the site amplification term at the target station is then predicted from stations farther away than its range $\thS$.

    \begin{table}[H]
		\centering
		\caption{Relative change in the held-out RMSE of model $A$ with respect to model $B$, as a percentage (negative values favour $A$), for each exclusion radius $R$. Two-way cluster-robust $p$-values for the paired differences in squared errors are given in parentheses.}
		\label{tab:compare}
		\footnotesize
		\setlength{\tabcolsep}{3pt}
		\begin{tabular}{lrrrrr}
			\toprule
			& \multicolumn{5}{c}{Exclusion radius $R$ (km)} \\
			\cmidrule(l){2-6}
			$A$ vs $B$ & 0 & 0.5 & 1 & 1.5 & 3 \\
			\midrule
			\multicolumn{6}{l}{\emph{ShakeMap}} \\
			\mdl{1DS+S2S} vs \mdl{1DS} & $-4.5\%$ (0.032) & $-3.8\%$ (0.046) & $-2.9\%$ (0.050) & $-3.1\%$ (0.195) & $+1.2\%$ (0.609) \\
			\mdl{2DS+S2S} vs \mdl{1DS+S2S} & $-3.1\%$ (0.667) & $-2.4\%$ (0.687) & $-7.1\%$ (0.247) & $-10.0\%$ (0.121) & $-19.3\%$ (0.050) \\
			\mdl{3DS+S2S} vs \mdl{1DS+S2S} & $-4.8\%$ (0.391) & $-2.4\%$ (0.625) & $-6.2\%$ (0.192) & $-7.9\%$ (0.127) & $-17.3\%$ (0.075) \\
			\mdl{3DS+S2S} vs \mdl{2DS+S2S} & $-1.8\%$ (0.668) & $+0.1\%$ (0.985) & $+1.0\%$ (0.798) & $+2.4\%$ (0.497) & $+2.5\%$ (0.585) \\
			\mdl{2DS} vs \mdl{1DS} & $-5.4\%$ (0.044) & $-6.7\%$ (0.010) & $-10.2\%$ (0.012) & $-12.3\%$ (0.027) & $-19.2\%$ (0.045) \\
			\mdl{2DS+S2S} vs \mdl{2DS} & $-2.1\%$ (0.772) & $+0.6\%$ (0.924) & $+0.4\%$ (0.949) & $-0.6\%$ (0.918) & $+1.1\%$ (0.865) \\
			\addlinespace[6pt]
			\multicolumn{6}{l}{\emph{GMF}} \\
			\mdl{1DS+S2S} vs \mdl{1DS} & $-8.3\%$ (0.010) & $-6.1\%$ (0.037) & $-3.8\%$ (0.059) & $-2.4\%$ (0.154) & $+2.0\%$ (0.325) \\
			\mdl{2DS+S2S} vs \mdl{1DS+S2S} & $+1.1\%$ (0.737) & $+1.9\%$ (0.543) & $+0.3\%$ (0.923) & $-1.0\%$ (0.763) & $-5.4\%$ (0.230) \\
			\mdl{3DS+S2S} vs \mdl{1DS+S2S} & $-0.1\%$ (0.976) & $+1.3\%$ (0.631) & $-0.2\%$ (0.947) & $-1.5\%$ (0.589) & $-7.7\%$ (0.136) \\
			\mdl{3DS+S2S} vs \mdl{2DS+S2S} & $-1.2\%$ (0.523) & $-0.5\%$ (0.771) & $-0.5\%$ (0.807) & $-0.4\%$ (0.816) & $-2.4\%$ (0.383) \\
			\mdl{2DS} vs \mdl{1DS} & $-0.1\%$ (0.809) & $-0.3\%$ (0.629) & $-0.7\%$ (0.170) & $-1.0\%$ (0.136) & $-2.0\%$ (0.050) \\
			\mdl{2DS+S2S} vs \mdl{2DS} & $-7.1\%$ (0.108) & $-4.1\%$ (0.333) & $-2.8\%$ (0.524) & $-2.4\%$ (0.547) & $-1.6\%$ (0.718) \\
			\bottomrule
		\end{tabular}
	\end{table}
	
    Regarding the contribution of PSmA and MI reports, the crowdsourced datasets improve the ShakeMap and the GMF only when the nearest station is far from the target (Figure~\ref{fig:ablation}). Compared with \mdl{1DS+S2S}, models \mdl{2DS+S2S} and \mdl{3DS+S2S} reduce the ShakeMap RMSE by at most $5\%$ for $R\leq0.5$~km, and none of these reductions is significant. At $R=3$~km, the reductions increase to $19.3\%$ for \mdl{2DS+S2S} ($p=0.0499$) and $17.3\%$ for \mdl{3DS+S2S} ($p=0.075$). Although each $p$-value taken alone gives weak evidence, the reductions grow with $R$ in both models and in all the sensitivity analyses (Section~\ref{app:sensitivity}). Adding MI reports to PGA and PSmA does not significantly improve the PGA predictions (all $p>0.49$). For the GMF, the improvements of \mdl{2DS+S2S} and \mdl{3DS+S2S} over \mdl{1DS+S2S} are small and not significant. Hence, PSmA improves the prediction mainly through the observations of the earthquake itself, that is, through the estimation of $\dB_E$ and $\dW_{\PGA,ES}$, rather than through the site amplification term, particularly when no station is nearby.    

    \section{Discussion and conclusions}\label{sec:conclusions}
    
    We proposed a statistical framework for estimating ground-motion fields and generating ShakeMaps through the joint analysis of peak ground accelerations (PGAs) recorded by seismological stations and citizen data, including smartphone-based peak accelerations (PSmAs) and macroseismic intensity (MI) reports. The framework is based on a spatial multivariate with shared ground-motion components that allow data fusion.
    
    Model parameters and a site amplification map are learned considering past earthquakes. The framework is thus particularly suitable for areas with a significant past and ongoing seismicity.
    Once estimated, the model provides both ground motion fields (GMFs) for hypothetical earthquake scenarios and ShakeMaps for new earthquakes. 
    
    The framework has been applied to the Campi Flegrei area in Italy and validated considering 34 earthquakes. Results highlight three main findings. First, PGA, PSmA and MI reports reduce the prediction error with respect to the GMF. Second, the spatially-correlated site amplification term estimated from past earthquakes improves GMF and ShakeMaps at sites without seismological stations. This hold particularly for GMF, although the contribution of the amplification term decreases as the distance between the site and the nearest station increases. Third, PSmAs improve the ShakeMap primarily where station coverage is sparse. Adding MI reports to the model does not significantly improve PGA predictions but reduces the variance of the estimated site amplification map, and the model allows estimation of the earthquake intensity map. 
    
    Several limitations remain. The site amplification term is learned from sites observed in several earthquakes: the 39 stations are observed repeatedly, whereas a PSmA cell is observed in a median of two earthquakes, so that the contribution of PSmA to the field is limited in this catalogue and should grow as more earthquakes are recorded. Dependence among predictions also reduces the effective sample size. Fields estimated with and without PSmA differ and have not been assessed against geological information. Moreover, a site amplification term specific for PSmA cells cannot be separated from the site amplification term, because stations and smartphones are rarely at the same sites; such an effect is therefore absorbed by $\dSS_S$ through the loading $\gS$. Crowdsourced observations are also subject to selection through reporting thresholds and cell-retention criteria.
    
    Evaluation is restricted to point predictions at station sites, which may not represent all the locations of a map, in particular those far from any station, and treats the estimated site amplification term as known. Accounting for its uncertainty and evaluating predictive intervals are natural extensions. Some analysis choices were informed by preliminary exploration; their influence was assessed through sensitivity analyses, except for the felt-report retention threshold.
    
    Operationally, preliminary magnitude and hypocentre estimates and differences in data-arrival times require successive ShakeMap updates. Application beyond the observed magnitude range also requires caution, particularly where site response may become non-linear. Once estimated, however, the model produces scenario GMFs and updates ShakeMaps and intensity maps through straightforward matrix operations.
    
    The framework can be extended to other geographical areas after assessing its assumptions and data-aggregation choices. The results suggest that PSmA are particularly useful for PGA prediction where station coverage is sparse, a finding that warrants validation on other networks and earthquake sequences.

\section*{Data availability}

The data and the code that reproduce all the results of this paper are available at \url{https://github.com/tedescolor/campi-flegrei-shakemaps}. The station PGA values are those published in the station lists of the INGV ShakeMaps (\url{https://shakemap.ingv.it}). The smartphone accelerations and the MI reports were collected by the Earthquake Network initiative. The computations were carried out in Python with NumPy, SciPy and pandas; the estimation of model \mdl{3DS+S2S} on the complete catalogue takes about five minutes on a standard workstation.

\section*{Acknowledgements}

We thank the citizens who take part in the Earthquake Network initiative, and INGV for the station data. We are grateful to Fabrice Cotton of the Seismic Hazard and Risk Dynamics section at the GFZ Helmholtz Centre for Geosciences, Potsdam, for his helpful suggestions. 

Generative artificial intelligence tools were used to assist with code development and with proofreading the manuscript; the authors reviewed all the results and the text and take full responsibility for the content of the paper.

\section*{Funding}

This work was partially funded by the European Union under the Horizon Europe programme, project EARTH-AID (grant agreement No.~101291194). Views and opinions expressed are however those of the authors only and do not necessarily reflect those of the European Union or the European Research Executive Agency (REA). Neither the European Union nor the granting authority can be held responsible for them. Lorenzo Tedesco also acknowledges the support of the INdAM group ``Gruppo Nazionale per il Calcolo Scientifico'' (GNCS), of which he is a member.

\section*{Conflict of interest}

The authors declare no conflict of interest.

\section*{Supplementary material}

The Supplementary material contains Sections~\ref{app:figures}--\ref{app:test}: supplementary figures and tables, the sensitivity analyses, the earthquake catalogue, the model specification, the estimation algorithm, the predictors, the validation of the intensity maps, the estimation in the validation folds and the test used to compare the model variants.

\bibliographystyle{oup-abbrvnat}
\bibliography{references}

\clearpage
\begin{center}
{\Large\bfseries Supplementary material}
\end{center}
\noindent The sections, equations, figures and tables of the Supplementary material are numbered with the prefix S; references without the prefix are to the paper.

\setcounter{section}{0}\setcounter{equation}{0}\setcounter{figure}{0}\setcounter{table}{0}
\renewcommand{\thesection}{S\arabic{section}}\renewcommand{\theequation}{S\arabic{equation}}
\renewcommand{\thefigure}{S\arabic{figure}}\renewcommand{\thetable}{S\arabic{table}}

    This document provides supplementary results and the methodological details of the analysis. Section~\ref{app:figures} presents supplementary figures, the held-out RMSEs and the sensitivity analyses for the range of the site amplification term and the PSmA cell size. Section~\ref{app:catalogue} reports the earthquake catalogue and the corresponding observation counts, and Section~\ref{app:felt-levels} lists the felt-report intensity levels available in the Earthquake Network App. Section~\ref{app:model} gives the full model specification, and Section~\ref{app:em} describes the likelihood and the ECM algorithm used for parameter estimation. Section~\ref{app:pred} derives the predictors for ground motion, the site amplification term and intensity, and Section~\ref{app:intensity} reports the validation of the intensity maps. Section~\ref{app:fold} details the estimation within the validation folds, and Section~\ref{app:test} describes the two-way cluster-robust test used to compare the models.

	\section{Supplementary figures}\label{app:figures}
	
	\begin{figure}[htbp]
		\centering
		\includegraphics[width=0.6\textwidth]{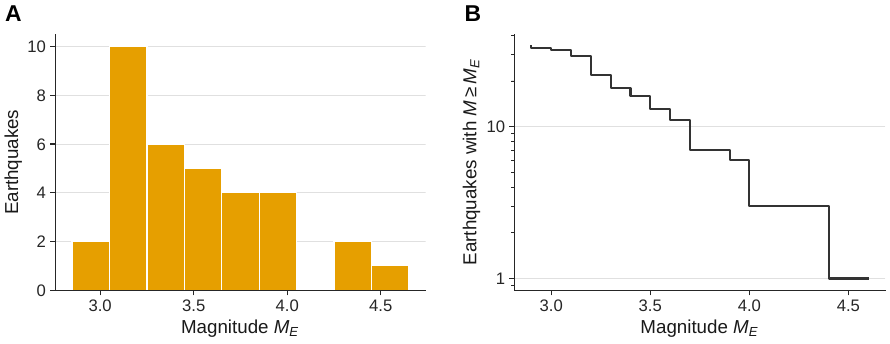}
		\caption{Magnitudes of the 34 earthquakes: \textbf{A} histogram and \textbf{B} number of earthquakes with magnitude at least $M_E$, on a logarithmic axis.}
		\label{fig:supp-magnitudes}
	\end{figure}
	
	\begin{figure}[htbp]
		\centering
		\includegraphics[width=0.6\textwidth]{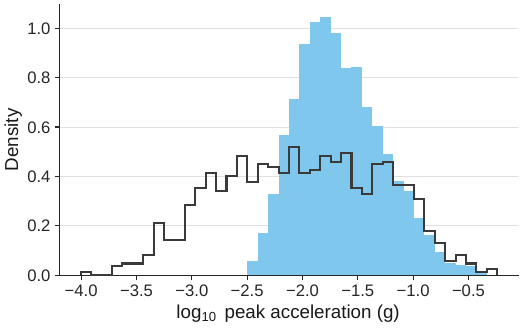}
		\caption{Distribution of $\log_{10}$ acceleration (in $g$) for the 901 station records (black line) and the 4195 values of the $0.20$~km PSmA cells (blue bars).}
		\label{fig:supp-amplitudes}
	\end{figure}
	
	\begin{figure}[htbp]
		\centering
		\includegraphics[width=0.6\textwidth]{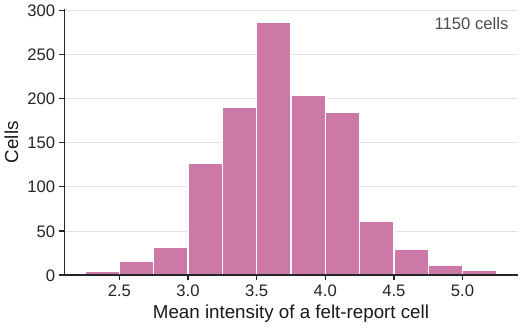}
		\caption{Mean intensity of the 1150 MI cells with at least five reports.}
		\label{fig:supp-felt}
	\end{figure}

	\begin{figure}[htbp]
		\centering
		\includegraphics[width=0.95\textwidth]{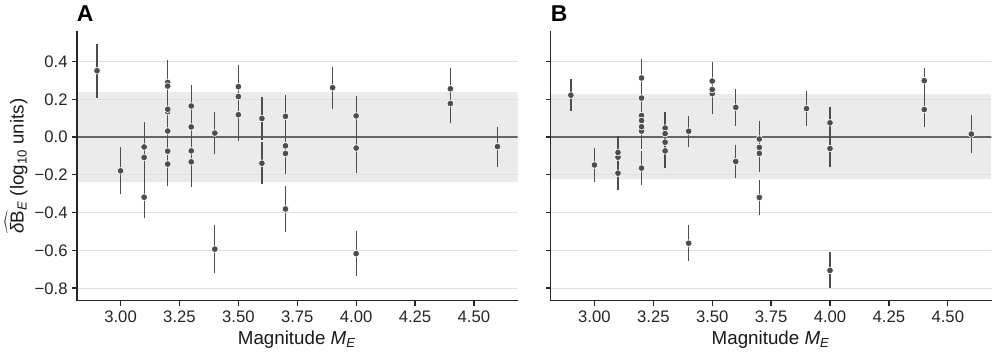}
		\caption{As Figure~\ref{fig:eventterm}A, for \textbf{A} \mdl{1DS+S2S} and \textbf{B} \mdl{2DS+S2S}.}
		\label{fig:supp-eventterm}
	\end{figure}

	\begin{figure}[htbp]
		\centering
		\includegraphics[width=0.65\textwidth]{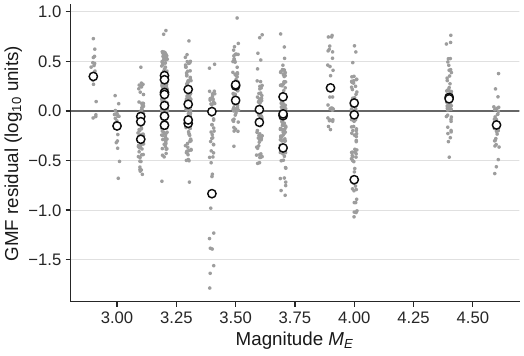}
		\caption{GMF residuals at the stations under \mdl{3DS+S2S} as a function of magnitude. Small dots are individual station residuals, and open circles the mean of each earthquake.}
		\label{fig:supp-resid-m}
	\end{figure}

	\FloatBarrier

	\begin{table}[htbp]
		\centering
		\caption{Held-out RMSE on the $\log_{10}$ PGA scale for each model and exclusion radius $R$ (km). Each entry is based on 901 predictions. Radii of $1.5$ and $3$~km are stress tests (Section~\ref{sec:holdout}).}
		\label{tab:rmse}
		\small
		\begin{tabular}{lrrrrrcrrrrr}
			\toprule
			& \multicolumn{5}{c}{ShakeMap} && \multicolumn{5}{c}{GMF} \\
			\cmidrule{2-6}\cmidrule{8-12}
			$R$ & 0 & 0.5 & 1 & 1.5 & 3 && 0 & 0.5 & 1 & 1.5 & 3 \\
			\midrule
			\mdl{1DS}   & 0.316 & 0.353 & 0.395 & 0.419 & 0.442 && 0.476 & 0.479 & 0.485 & 0.488 & 0.488 \\
			\mdl{1DS+S2S} & 0.302 & 0.340 & 0.384 & 0.407 & 0.447 && 0.437 & 0.450 & 0.467 & 0.476 & 0.497 \\
			\mdl{2DS}   & 0.299 & 0.329 & 0.355 & 0.368 & 0.357 && 0.475 & 0.478 & 0.482 & 0.483 & 0.478 \\
			\mdl{2DS+S2S} & 0.293 & 0.331 & 0.356 & 0.366 & 0.361 && 0.441 & 0.458 & 0.468 & 0.471 & 0.470 \\
			\mdl{3DS}   & 0.301 & 0.332 & 0.361 & 0.377 & 0.371 && 0.469 & 0.471 & 0.476 & 0.475 & 0.461 \\
			\mdl{3DS+S2S} & 0.288 & 0.332 & 0.360 & 0.375 & 0.370 && 0.436 & 0.456 & 0.466 & 0.469 & 0.459 \\
			\bottomrule
		\end{tabular}
	\end{table}

\subsection{Sensitivity to the fixed choices}\label{app:sensitivity}

To study the sensitivity of the results to the fixed choices, we repeat the complete validation with the range of the site amplification term set to $0.24$ and $0.70$~km, which are the endpoints of the profile likelihood interval. We also repeat it using PSmA cells with side length $0.50$~km instead of $0.20$~km. The results are given in Table~\ref{tab:sensitivity}, which reports the ShakeMap comparisons and, for the site amplification term, also the GMF comparison. Note that changing the cell size does not affect models without PSmA, while changing the range does not affect models without a site amplification term. We also verified these equalities numerically.

The contribution of the site amplification term to the ShakeMap changes with its range. When the range is $0.24$~km, the reduction in RMSE for $R=0$ is $1.0\%$ ($p=0.61$), and none of the comparisons is significant. At this range, the prior correlation between two locations separated by the median station spacing is only $0.19$. Hence, little information on the field can be transferred from one station to the next. When the range is $0.70$~km, the reductions in RMSE are between $5\%$ and $6\%$ for $R\leq1$~km. Among these comparisons, only the one for $R=1$~km is significant ($p=0.035$). Thus, for the ShakeMap at small exclusion radii, the improvement has the same direction at the profile maximum and at the upper endpoint, although its size and significance depend on the selected range.

For the GMF, the contribution of the site amplification term is less sensitive to the choice of its range. At $R=0$, the reduction in RMSE varies between $6.9\%$ and $8.5\%$ for the three ranges considered, with $p\leq0.022$ in all cases.

Finally, the smartphone contribution increases with the exclusion radius in all the sensitivity analyses. When cells with side length $0.50$~km are used, the reduction in RMSE from \mdl{1DS+S2S} to \mdl{2DS+S2S} is $11.8\%$ at $R=1$~km ($p=0.071$), compared with $7.1\%$ in the primary analysis. At $R=3$~km, the reduction is significant at the $5\%$ level when using the shorter range and in the primary analysis. The corresponding $p$-values are $0.059$ for the cells with side length $0.50$~km and $0.12$ for the longer range. In none of the sensitivity analyses do we find a significant difference between \mdl{3DS+S2S} and \mdl{2DS+S2S}.
	
	\begin{table}[htbp]
		\centering
		\caption{Sensitivity of the main model comparisons to the range of the site amplification term and to the PSmA cell size. Entries are relative changes in held-out RMSE, in percent, with two-way cluster-robust $p$-values in parentheses. The primary analysis uses a range of $0.45$~km and cells of $0.20$~km; each alternative changes one of these choices.}
		\label{tab:sensitivity}
		\footnotesize
		\setlength{\tabcolsep}{3pt}
		\begin{tabular}{lrrrrr}
			\toprule
			& \multicolumn{5}{c}{Exclusion radius $R$ (km)} \\
			\cmidrule(l){2-6}
			Analysis & 0 & 0.5 & 1 & 1.5 & 3 \\
			\midrule
			\multicolumn{6}{l}{\mdl{1DS+S2S} vs \mdl{1DS}, ShakeMap} \\
			\quad range $0.24$~km & $-1.0\%$ (0.609) & $+1.4\%$ (0.490) & $-1.0\%$ (0.611) & $-2.9\%$ (0.205) & $+1.5\%$ (0.542) \\
			\quad primary & $-4.5\%$ (0.032) & $-3.8\%$ (0.046) & $-2.9\%$ (0.050) & $-3.1\%$ (0.195) & $+1.2\%$ (0.609) \\
			\quad range $0.70$~km & $-5.3\%$ (0.184) & $-6.0\%$ (0.111) & $-6.0\%$ (0.035) & $-2.9\%$ (0.290) & $+0.5\%$ (0.837) \\
			\addlinespace[6pt]
			\multicolumn{6}{l}{\mdl{1DS+S2S} vs \mdl{1DS}, GMF} \\
			\quad range $0.24$~km & $-6.9\%$ (0.016) & $-3.5\%$ (0.131) & $-2.5\%$ (0.172) & $-2.4\%$ (0.126) & $+2.2\%$ (0.297) \\
			\quad primary & $-8.3\%$ (0.010) & $-6.1\%$ (0.037) & $-3.8\%$ (0.059) & $-2.4\%$ (0.154) & $+2.0\%$ (0.325) \\
			\quad range $0.70$~km & $-8.5\%$ (0.022) & $-7.0\%$ (0.059) & $-5.7\%$ (0.043) & $-2.3\%$ (0.274) & $+1.3\%$ (0.453) \\
			\addlinespace[6pt]
			\multicolumn{6}{l}{\mdl{2DS+S2S} vs \mdl{1DS+S2S}, ShakeMap} \\
			\quad range $0.24$~km & $-1.9\%$ (0.757) & $-2.9\%$ (0.579) & $-6.3\%$ (0.235) & $-8.9\%$ (0.126) & $-19.7\%$ (0.034) \\
			\quad primary & $-3.1\%$ (0.667) & $-2.4\%$ (0.687) & $-7.1\%$ (0.247) & $-10.0\%$ (0.121) & $-19.3\%$ (0.050) \\
			\quad range $0.70$~km & $-5.0\%$ (0.511) & $-3.4\%$ (0.605) & $-6.9\%$ (0.292) & $-10.2\%$ (0.155) & $-15.7\%$ (0.125) \\
			\quad cells $0.50$~km & $-3.8\%$ (0.574) & $-6.1\%$ (0.307) & $-11.8\%$ (0.071) & $-12.3\%$ (0.085) & $-19.1\%$ (0.059) \\
			\addlinespace[6pt]
			\multicolumn{6}{l}{\mdl{3DS+S2S} vs \mdl{1DS+S2S}, ShakeMap} \\
			\quad range $0.24$~km & $-3.2\%$ (0.543) & $-2.6\%$ (0.560) & $-4.9\%$ (0.268) & $-6.3\%$ (0.206) & $-16.8\%$ (0.079) \\
			\quad primary & $-4.8\%$ (0.391) & $-2.4\%$ (0.625) & $-6.2\%$ (0.192) & $-7.9\%$ (0.127) & $-17.3\%$ (0.075) \\
			\quad range $0.70$~km & $-7.4\%$ (0.201) & $-4.1\%$ (0.444) & $-6.9\%$ (0.157) & $-9.3\%$ (0.085) & $-16.3\%$ (0.095) \\
			\quad cells $0.50$~km & $-4.5\%$ (0.439) & $-3.8\%$ (0.445) & $-9.1\%$ (0.074) & $-9.0\%$ (0.117) & $-17.5\%$ (0.085) \\
			\addlinespace[6pt]
			\multicolumn{6}{l}{\mdl{3DS+S2S} vs \mdl{2DS+S2S}, ShakeMap} \\
			\quad range $0.24$~km & $-1.3\%$ (0.690) & $+0.3\%$ (0.909) & $+1.6\%$ (0.615) & $+2.9\%$ (0.350) & $+3.6\%$ (0.387) \\
			\quad primary & $-1.8\%$ (0.668) & $+0.1\%$ (0.985) & $+1.0\%$ (0.798) & $+2.4\%$ (0.497) & $+2.5\%$ (0.585) \\
			\quad range $0.70$~km & $-2.5\%$ (0.626) & $-0.7\%$ (0.872) & $0.0\%$ (0.996) & $+1.0\%$ (0.807) & $-0.7\%$ (0.893) \\
			\quad cells $0.50$~km & $-0.7\%$ (0.878) & $+2.4\%$ (0.519) & $+3.0\%$ (0.458) & $+3.8\%$ (0.306) & $+2.1\%$ (0.663) \\
			\bottomrule
		\end{tabular}
	\end{table}

	\FloatBarrier
	\section{Earthquake catalogue}\label{app:catalogue}

	Table~\ref{tab:catalogue} lists the 34 earthquakes used in this study. The number in the first column is the one used to refer to an earthquake in the text and in the figures.

	\begin{table}[htbp]
		\centering
		\caption{The 34 earthquakes, in chronological order. The number in the first column identifies the earthquake in the text and in the figures; the event ID is the INGV identifier. Origin times are UTC, and the magnitude is the one reported by INGV. For smartphones, all the PSmA records are used, and the table gives their number and the number of $0.20$~km cells into which they are averaged; for MI reports, it gives the number of reports received and the number of $0.01^\circ$ cells with at least five reports, which are the only ones that enter the model. The last column is the predicted between-event term $\widehat{\delta\mathrm{B}}_E$ under \mdl{3DS+S2S} ($\log_{10}$ units; Section~\ref{sec:eventterms}).}
		\label{tab:catalogue}
		\scriptsize
		\setlength{\tabcolsep}{2.6pt}
		\begin{tabular}{rrlrrrrrrrrrr}
			\toprule
			& & & & & & & Stations & \multicolumn{2}{c}{Smartphones} & \multicolumn{2}{c}{MI reports} & \\
			\cmidrule(lr){9-10}\cmidrule(lr){11-12}
			No. & Event ID & Origin time & Lat. & Lon. & Depth & $M_E$ & records & records & cells & reports & cells & $\widehat{\delta\mathrm{B}}_E$ \\
			& & (UTC) & ($^\circ$N) & ($^\circ$E) & (km) & & & & & & & \\
			\midrule
			 1 & 36365741 & 2023-10-02 20:08:26 & 40.8302 & 14.1495 & 2.61 & 4.0 & 18 & 67 & 62 & 1402 & 87 & $-0.09$ \\
			 2 & 38206821 & 2024-04-14 07:44:24 & 40.8282 & 14.1368 & 2.53 & 3.7 & 28 & 73 & 65 & 682 & 42 & $+0.01$ \\
			 3 & 38525651 & 2024-05-07 01:47:54 & 40.8270 & 14.1447 & 1.56 & 3.2 & 28 & 171 & 138 & 244 & 12 & $-0.17$ \\
			 4 & 38617181 & 2024-05-13 01:30:20 & 40.8283 & 14.0873 & 2.90 & 2.9 & 15 & 192 & 160 & 251 & 14 & $+0.24$ \\
			 5 & 38702441 & 2024-05-18 04:30:55 & 40.8350 & 14.1467 & 2.81 & 3.7 & 25 & 123 & 103 & 193 & 9 & $-0.34$ \\
			 6 & 38759411 & 2024-05-20 17:51:14 & 40.8358 & 14.1305 & 2.77 & 3.5 & 28 & 32 & 30 & 822 & 53 & $+0.34$ \\
			 7 & 38762031 & 2024-05-20 19:46:13 & 40.8263 & 14.1380 & 2.53 & 3.9 & 29 & 73 & 65 & 1208 & 81 & $+0.24$ \\
			 8 & 38797691 & 2024-05-22 06:28:00 & 40.8085 & 14.1077 & 2.55 & 3.6 & 32 & 54 & 52 & 659 & 41 & $+0.14$ \\
			 9 & 39089101 & 2024-06-08 02:09:03 & 40.8313 & 14.1517 & 2.60 & 3.7 & 29 & 207 & 165 & 1993 & 41 & $-0.05$ \\
			10 & 39254101 & 2024-06-18 01:58:24 & 40.8283 & 14.0882 & 2.89 & 3.4 & 29 & 202 & 160 & 315 & 18 & $+0.03$ \\
			11 & 39526921 & 2024-07-03 00:18:44 & 40.8203 & 14.1577 & 2.77 & 3.2 & 31 & 415 & 250 & 648 & 34 & $+0.23$ \\
			12 & 39774731 & 2024-07-18 06:08:37 & 40.8297 & 14.1468 & 2.39 & 3.6 & 31 & 154 & 132 & 688 & 38 & $-0.13$ \\
			13 & 40271581 & 2024-08-30 19:23:15 & 40.8282 & 14.1445 & 2.69 & 3.7 & 32 & 39 & 38 & 797 & 49 & $-0.09$ \\
			14 & 41633422 & 2025-02-05 07:52:02 & 40.8313 & 14.1480 & 2.73 & 3.2 & 17 & 33 & 30 & 313 & 19 & $+0.12$ \\
			15 & 41722632 & 2025-02-17 07:12:10 & 40.8315 & 14.1377 & 2.49 & 3.2 & 35 & 83 & 78 & 424 & 24 & $+0.01$ \\
			16 & 41737592 & 2025-02-18 02:22:19 & 40.8313 & 14.1423 & 2.15 & 3.1 & 19 & 249 & 194 & 351 & 19 & $-0.11$ \\
			17 & 41749832 & 2025-02-19 00:31:12 & 40.8345 & 14.1480 & 2.06 & 3.1 & 20 & 303 & 194 & 466 & 28 & $-0.10$ \\
			18 & 41750822 & 2025-02-19 03:04:15 & 40.8300 & 14.1462 & 2.21 & 3.0 & 21 & 204 & 152 & 178 & 9 & $-0.16$ \\
			19 & 41859192 & 2025-03-06 23:38:43 & 40.8252 & 14.1318 & 0.52 & 3.4 & 20 & 135 & 108 & 369 & 20 & $-0.58$ \\
			20 & 41892682 & 2025-03-11 02:04:09 & 40.8285 & 14.1380 & 2.48 & 3.2 & 32 & 328 & 221 & 491 & 33 & $+0.11$ \\
			21 & 41936002 & 2025-03-14 18:44:10 & 40.8197 & 14.1575 & 2.76 & 3.5 & 18 & 51 & 48 & 842 & 52 & $+0.05$ \\
			22 & 42698352 & 2025-05-13 10:07:45 & 40.8282 & 14.1103 & 2.61 & 4.4 & 35 & 49 & 49 & 1076 & 67 & $+0.17$ \\
			23 & 42701812 & 2025-05-13 12:58:42 & 40.8250 & 14.1238 & 2.22 & 3.2 & 15 & 58 & 55 & 753 & 35 & $+0.32$ \\
			24 & 43158122 & 2025-06-21 03:00:12 & 40.8377 & 14.1227 & 2.61 & 3.2 & 34 & 332 & 246 & 170 & 5 & $+0.06$ \\
			25 & 43270472 & 2025-06-30 10:47:11 & 40.8080 & 14.0958 & 3.90 & 4.6 & 34 & 36 & 36 & 741 & 41 & $-0.06$ \\
			26 & 43451602 & 2025-07-18 07:14:22 & 40.8170 & 14.1557 & 2.53 & 4.0 & 34 & 147 & 127 & 822 & 53 & $+0.10$ \\
			27 & 43928662 & 2025-09-01 02:55:45 & 40.8230 & 14.1372 & 2.29 & 4.0 & 26 & 150 & 110 & 231 & 16 & $-0.72$ \\
			28 & 43933792 & 2025-09-01 15:22:01 & 40.8290 & 14.1470 & 2.18 & 3.3 & 17 & 66 & 65 & 532 & 30 & $-0.02$ \\
			29 & 44345642 & 2025-10-04 22:50:25 & 40.8260 & 14.1332 & 2.40 & 3.3 & 34 & 194 & 151 & 341 & 20 & $+0.05$ \\
			30 & 44524112 & 2025-10-25 22:51:49 & 40.8313 & 14.1405 & 2.35 & 3.1 & 34 & 145 & 117 & 285 & 14 & $-0.21$ \\
			31 & 44730652 & 2025-11-25 22:21:54 & 40.8285 & 14.1402 & 2.67 & 3.3 & 25 & 97 & 84 & 507 & 28 & $-0.05$ \\
			32 & 45232062 & 2026-02-28 10:19:07 & 40.8352 & 14.1398 & 2.69 & 3.5 & 16 & 45 & 44 & 520 & 26 & $+0.27$ \\
			33 & 45526562 & 2026-04-07 02:32:57 & 40.8247 & 14.1437 & 2.37 & 3.3 & 28 & 441 & 268 & 284 & 21 & $+0.03$ \\
			34 & 45927482 & 2026-05-21 03:50:52 & 40.8060 & 14.1062 & 3.13 & 4.4 & 32 & 544 & 398 & 1057 & 71 & $+0.35$ \\
			\bottomrule
		\end{tabular}
	\end{table}

	\FloatBarrier
	\section{Felt-report intensity levels}\label{app:felt-levels}

	Table~\ref{tab:felt-levels} lists the intensity levels that EQN users can choose when they report an earthquake, with the description shown in the app. Only reports with level VII or lower are used in this study.

	\begin{table}[htbp]
		\centering
		\caption{Intensity levels offered by the EQN app for MI reports, with the descriptions shown to the users. Reports with levels VIII to XII are excluded from the analysis (Section~\ref{sec:data}).}
		\label{tab:felt-levels}
		\small
		\begin{tabular}{c p{0.68\textwidth} c}
			\toprule
			Level & Description in the app & Used \\
			\midrule
			II & Barely perceived & yes \\
			III & Vibrations similar to a truck passing by & yes \\
			IV & Vibrations of windows, slight oscillations of hanging objects & yes \\
			V & Falling objects from the shelves & yes \\
			VI & Small cracks in buildings and shattered windows & yes \\
			VII & Damages in buildings, difficulty in standing up & yes \\
			\addlinespace[6pt]
			VIII & Evident damages in buildings and partial collapses & no \\
			IX & Consistent collapses in buildings, people thrown to the ground & no \\
			X & Whole buildings collapsed & no \\
			XI & Destruction of entire urban centres, many victims, crevices in the ground and landslides & no \\
			XII & Disruption of the soil, displacement of the earth's crust & no \\
			\bottomrule
		\end{tabular}
	\end{table}

	\FloatBarrier
	\section{Model specification}\label{app:model}

	This section writes the model of Section~\ref{sec:model} in matrix form, one earthquake at a time. Section~\ref{app:variants} fixes the notation for the six models and groups their parameters. Sections~\ref{app:obs}--\ref{app:random} define the observations, the mean and the random components. Section~\ref{app:condmodel} combines them into the distribution of the observations of an earthquake given the site amplification term, which is the starting point of the likelihood in Section~\ref{app:em}.

	\subsection{The six models}\label{app:variants}

	The six models differ in two respects: the set $\mathcal K$ of datasets and the presence of the site amplification term. Models \mdl{1DS}, \mdl{2DS} and \mdl{3DS} use $\mathcal K=\{\PGA\}$, $\mathcal K=\{\PGA,\PSmA\}$ and $\mathcal K=\{\PGA,\PSmA,\MI\}$, respectively, and the suffix \mdl{+S2S} adds the term $\dSS_S$. A model contains only the equations among \eqref{eq:station}--\eqref{eq:felt} of the datasets in $\mathcal K$, and only the parameters that appear in them, which are listed in Table~\ref{tab:variants}. In the estimation algorithm, these parameters are grouped into three vectors: the regression parameters $\bm\xi=(\bm\beta_{\PGA}^\top,\bm\beta_{\PSmA}^\top,\alpha_0)^\top$, the parameters of the covariance matrix of an earthquake $\bm\psi=(v^2_{\PGA},v^2_{\PSmA},\rho,\thW,\phi^2_{\PSmA},\phi^2_{\MI},\tau^2,\gB)^\top$, and the remaining parameters $\bm\zeta=(\gS,\alpha_1,\vS)^\top$. In each model, the three vectors contain only the parameters of that model in Table~\ref{tab:variants}; for example, in \mdl{1DS} $\bm\xi=\bm\beta_{\PGA}$, $\bm\psi=(v^2_{\PGA},\thW,\tau^2)^\top$, and $\bm\zeta$ is empty. In all the models, the station error variance is fixed at $\phi^2_{\PGA}=10^{-4}$. In the models with the site amplification term, its range is fixed at $\thS=0.45$~km (Section~\ref{sec:random}).

	In the rest of Sections~\ref{app:model} and~\ref{app:em}, the formulas are written for the most general model, \mdl{3DS+S2S}. The other models are obtained in two ways. For a model with fewer datasets, the rows, the blocks and the parameters of the missing datasets are removed. For a model without the site amplification term, $\dSS_S$ is set to zero, so that all the terms involving $\bdSS$, $\gS$ and $\vS$ disappear. When a step of the estimation changes between models in a less obvious way, we state it explicitly.

	\subsection{Observations and sites}\label{app:obs}

	A site is a location rounded to $10^{-4}$ degrees, approximately 11~m in latitude. In the INGV station lists, the coordinates of two stations differ by about 10~m between earthquakes; all the records of a station are assigned the coordinates it has in most of its records, so that each station is a single site. Station records are observed at the station sites, while the smartphone and felt-report observations are cell means assigned to the centres of their cells.

	For a PSmA record at latitude $\mathrm{lat}$ and longitude $\mathrm{lon}$, in degrees, the indices of its cell are
	\[
	\left(
	\operatorname{round}(k_{\mathrm{lat}}\,\mathrm{lat}/L),\,
	\operatorname{round}(k_{\mathrm{lon}}\,\mathrm{lon}/L)
	\right),
	\qquad
	k_{\mathrm{lat}}=111.19,
	\quad
	k_{\mathrm{lon}}=111.19\cos(40.83^\circ),
	\]
	where $L$ is the side of the cell in km and $k_{\mathrm{lat}}$ and $k_{\mathrm{lon}}$ are the lengths in km of one degree of latitude and of longitude at the latitude of Campi Flegrei. Since $k_{\mathrm{lon}}$ is fixed, the same grid is used for all the earthquakes, and the same cell is the same site in every earthquake. The cell observation is the mean of the $\log_{10}$ PSmA values of the records in the cell, expressed in units of $g$, and it is assigned to the centre of the cell. For example, with $L=0.20$~km, a record at $(\mathrm{lat},\mathrm{lon})=(40.8302^\circ,14.1495^\circ)$ has cell indices
	\[
	(i,j)=
	\bigl(
	\operatorname{round}(22699.55),\,
	\operatorname{round}(5952.14)
	\bigr)
	=(22700,5952),
	\]
	and the centre of its cell is $(iL/k_{\mathrm{lat}},\,jL/k_{\mathrm{lon}})\approx(40.83101^\circ,14.14916^\circ)$.

	MI reports are assigned to a fixed grid of cells of $0.01^\circ\times0.01^\circ$. Reports with intensity above VII, or located more than 30~km from the epicentre, are excluded, and a cell--earthquake observation is retained only when it contains at least five reports.

	The observations of earthquake $E$ are stacked in the vector
	\[
	\bm y_E=
	\bigl(
	\bm y_{\PGA,E}^{\top},
	\bm y_{\PSmA,E}^{\top},
	\bm y_{\MI,E}^{\top}
	\bigr)^\top,
	\]
	where $\bm y_{\PGA,E}$ contains the $m_{\PGA,E}$ station records $\log_{10}[Y_{\PGA,ES}]$, $\bm y_{\PSmA,E}$ the $m_{\PSmA,E}$ PSmA cell means $\log_{10}[Y_{\PSmA,ES}]$, and $\bm y_{\MI,E}$ the $m_{\MI,E}$ MI cell means $Y_{\MI,ES}$. The length of $\bm y_E$ is $m_E=\sum_{k\in\mathcal K}m_{k,E}$, and its $j$th element is observed at site $S_{Ej}$, $j=1,\ldots,m_E$.

	The site amplification term connects the earthquakes, because the same site can be observed in several of them. Let $\mathcal S=\{S_1,\ldots,S_{N_S}\}$ be the set of distinct sites observed in at least one earthquake by the datasets of the model. It contains the 39 stations, the 1096 PSmA cells in the models with PSmA and the 144 MI cells in the models with MI reports, so that $N_S=39$, $1135$ and $1279$ in the models with one, two and three datasets. The $m_E\times N_S$ incidence matrix ${H}_E$ has entries $({H}_E)_{jk}=1$ if $S_{Ej}=S_k$ and zero otherwise, so that the vector ${H}_E\bdSS$ contains the values of the site amplification term at the sites of the observations of earthquake $E$. In the validation folds (Section~\ref{app:fold}), the station records that are left out are deleted from $\bm y_E$ and from the rows of ${H}_E$, while $\mathcal S$ is not changed, so that the site amplification term remains defined at the held-out stations.

	\subsection{Mean structure}\label{app:mean}

	For a site $S$ at great-circle (epicentral) distance $R_{ES}$ from the epicentre of earthquake $E$, with hypocentral depth $h_E$, the hypocentral distance is
	\[
	\Rh_{ES}=
	\left\{
	h_E^2+
	4R_\oplus(R_\oplus-h_E)
	\sin^2\!\left(\frac{R_{ES}}{2R_\oplus}\right)
	\right\}^{1/2},
	\qquad
	R_\oplus=6371~\text{km}.
	\]
	With the regression vector
	\[
	\bm x_{ES}=
	\bigl(
	1,\;M_E,\;\log_{10}\Rh_{ES},\;
	M_E\log_{10}\Rh_{ES},\;\Rh_{ES}
	\bigr)^\top,
	\]
	the isotropic decay of Section~\ref{sec:model} is $f_k(\Rh_{ES})=\bm x_{ES}^\top\bm\beta_k$, for $k\in\{\PGA,\PSmA\}$. For each dataset $k\in\mathcal K$, let ${X}_{k,E}$ be the $m_{k,E}\times5$ matrix whose rows are the vectors $\bm x_{ES}^\top$ at the sites of the observations of dataset $k$ in earthquake $E$, in the same order as in $\bm y_{k,E}$, and let $\bm 1_{m}$ denote a vector of $m$ ones.

	Since the random components have mean zero, \eqref{eq:station}--\eqref{eq:felt} give $\E(\bm y_E)={X}_E\bm\xi$, which is the vector $\bm\mu_E$ in \eqref{eq:condmodel-main}, where the regression parameters $\bm\xi$ and the design matrix ${X}_E$ depend on the datasets of the model as follows. In \mdl{1DS} and \mdl{1DS+S2S}, only the station records are used, and
	\[
	\bm\xi=\bm\beta_{\PGA},
	\qquad
	{X}_E={X}_{\PGA,E}.
	\]
	In \mdl{2DS} and \mdl{2DS+S2S}, the station records and the PSmA cells have their own isotropic decay, and
	\[
	\bm\xi=
	\begin{bmatrix}
		\bm\beta_{\PGA}\\
		\bm\beta_{\PSmA}
	\end{bmatrix},
	\qquad
	{X}_E=
	\begin{bmatrix}
		{X}_{\PGA,E} & \bm 0\\
		\bm 0 & {X}_{\PSmA,E}
	\end{bmatrix}.
	\]
	In \mdl{3DS} and \mdl{3DS+S2S}, by \eqref{eq:felt} the mean of a MI cell is $\alpha_0+\alpha_1\bm x_{ES}^\top\bm\beta_{\PGA}$, so that the MI cells depend on the same coefficients $\bm\beta_{\PGA}$ as the station records, and
	\[
	\bm\xi=
	\begin{bmatrix}
		\bm\beta_{\PGA}\\
		\bm\beta_{\PSmA}\\
		\alpha_0
	\end{bmatrix},
	\qquad
	{X}_E=
	\begin{bmatrix}
		{X}_{\PGA,E} & \bm 0 & \bm 0\\
		\bm 0 & {X}_{\PSmA,E} & \bm 0\\
		\alpha_1{X}_{\MI,E} & \bm 0 & \bm 1_{m_{\MI,E}}
	\end{bmatrix}.
	\]
	The dimension of $\bm\xi$ is therefore $b=5$, $10$ and $11$ for one, two and three datasets, and ${X}_E$ is an $m_E\times b$ matrix. In the three-dataset models, the last block row depends on $\alpha_1$, so that ${X}_E={X}_E(\alpha_1)$: for a fixed value of $\alpha_1$ the mean is linear in $\bm\xi$, but not jointly in $\bm\xi$ and $\alpha_1$. This is why $\alpha_1$ is not included in $\bm\xi$, and is updated in a separate step of the algorithm (Section~\ref{app:cm}).

	\subsection{Random components}\label{app:random}

	The random components are those of Section~\ref{sec:random}, evaluated at the sites of the observations. The vector of the site amplification term at the sites in $\mathcal S$ is
	\[
	\bdSS=
	\bigl(\dSS_{S_1},\ldots,\dSS_{S_{N_S}}\bigr)^\top
	\sim N(\bm 0,\vS\CS),
	\]
	where the entries of the correlation matrix $\CS$ are
	\[
	(\CS)_{kl}
	=
	\M\bigl(D_{S_k,S_l};\thS\bigr)
	+
	10^{-6}\,\mathbbm 1(k=l),
	\]
	Here, $\M$ is the Mat\'ern correlation function \eqref{eq:matern}, $D_{S,S'}$ is the great-circle distance in km and $\mathbbm 1(\cdot)$ is the indicator function. The term $10^{-6}\mathbbm 1(k=l)$ is a numerical regularisation that keeps $\CS$ invertible when two sites are very close. The same vector $\bdSS$ enters all the earthquakes.

	For each earthquake, the between-event term is $\dB_E\sim N(0,\tau^2)$, and the within-event terms at two sites $S$ and $S'$ have covariances
	\[
	\Cov\bigl(\dW_{k,ES},\dW_{k',ES'}\bigr)
	=
	V_{kk'}\,\M(D_{S,S'};\thW),
	\qquad
	k,k'\in\{\PGA,\PSmA\},
	\]
	where $V_{kk'}$ is the $(k,k')$ entry of the matrix ${V}$ of Section~\ref{sec:random}. Since $\M$ is a valid correlation function and ${V}$ is positive definite for positive variances and $|\rho|<1$, this is a valid bivariate covariance model \citep{wackernagel2003}. The measurement errors are independent across observations, with variance $\phi^2_{\PGA}$ for a station record, $\phi^2_{\PSmA}/n_{\PSmA,ES}$ for a PSmA cell containing $n_{\PSmA,ES}$ PSmA records, and $\phi^2_{\MI}/n_{\MI,ES}$ for a MI cell containing $n_{\MI,ES}$ MI reports.

	The site amplification term, the between-event terms, the within-event terms and the measurement errors are mutually independent. The between-event and within-event terms of different earthquakes are independent.

	\subsection{Loadings and the conditional model}\label{app:condmodel}

	In \eqref{eq:station}--\eqref{eq:felt}, each random component enters an observation multiplied by a coefficient, which we call its loading. For example, the site amplification term enters the PGA with coefficient one, the PSmA with coefficient $\gS$ and the intensity with coefficient $\alpha_1$. Table~\ref{tab:app-loadings} reports the loadings of all the random components, for the three types of observations.

	\begin{table}[htbp]
		\centering
		\caption{Loadings of the random components and variance of the measurement error for the three types of observations, as implied by \eqref{eq:station}--\eqref{eq:felt}. The loadings $\ell^{\PGA}_{Ej}$ and $\ell^{\PSmA}_{Ej}$ are those of $\dW_{\PGA,ES}$ and $\dW_{\PSmA,ES}$.}
		\label{tab:app-loadings}
		\begin{tabular}{lccccc}
			\toprule
			Observation $j$ of earthquake $E$ & $\ell^{\mathrm{S2S}}_{Ej}$ & $\ell^{\mathrm B}_{Ej}$ & $\ell^{\PGA}_{Ej}$ & $\ell^{\PSmA}_{Ej}$ & Error variance\\
			\midrule
			Station record      & $1$        & $1$        & $1$        & $0$ & $\phi^2_{\PGA}$\\
			PSmA cell     & $\gS$      & $\gB$      & $0$        & $1$ & $\phi^2_{\PSmA}/n_{\PSmA,ES}$\\
			MI cell    & $\alpha_1$ & $\alpha_1$ & $\alpha_1$ & $0$ & $\phi^2_{\MI}/n_{\MI,ES}$\\
			\bottomrule
		\end{tabular}
	\end{table}

	With this notation, the $j$th observation of earthquake $E$, observed at site $S=S_{Ej}$, is
	\[
	y_{Ej}=
	({X}_E\bm\xi)_j
	+\ell^{\mathrm{S2S}}_{Ej}\dSS_{S}
	+\ell^{\mathrm{B}}_{Ej}\dB_E
	+\ell^{\PGA}_{Ej}\dW_{\PGA,ES}
	+\ell^{\PSmA}_{Ej}\dW_{\PSmA,ES}
	+\dInst_{Ej},
	\]
	where $\dInst_{Ej}$ is the measurement error of the observation. Let $\bm\ell^{\mathrm{S2S}}_E$ and $\bm\ell^{\mathrm B}_E$ be the vectors of the loadings $\ell^{\mathrm{S2S}}_{Ej}$ and $\ell^{\mathrm B}_{Ej}$, $j=1,\ldots,m_E$. The contribution of the site amplification term to $\bm y_E$ is then ${Z}_E\bdSS$, with
	\[
	{Z}_E=\operatorname{diag}\bigl(\bm\ell^{\mathrm{S2S}}_E\bigr){H}_E.
	\]
	The within-event terms contribute a zero-mean Gaussian vector with covariance matrix ${W}_E$, whose entries are
	\[
	({W}_E)_{jj'}
	=
	\sum_{k,k'\in\{\PGA,\PSmA\}}
	\ell^{k}_{Ej}\,\ell^{k'}_{Ej'}\,V_{kk'}\,
	\M\bigl(D_{S_{Ej},S_{Ej'}};\thW\bigr),
	\]
	the measurement errors contribute a diagonal covariance matrix $\varPhi_E$ with the error variances of Table~\ref{tab:app-loadings}, and the between-event term contributes $\bm\ell^{\mathrm B}_E\dB_E$, with covariance matrix $\tau^2\bm\ell^{\mathrm B}_E\bm\ell^{\mathrm B\top}_E$.

	The between-event and within-event terms are Gaussian, enter linearly and are independent of $\bdSS$. Integrating them out, together with the measurement errors, gives the conditional model
	\begin{equation}\label{eq:condmodel}
		\bm y_E\mid\bdSS
		\sim
		N\bigl({X}_E\bm\xi+{Z}_E\bdSS,\;\varSigma_E\bigr),
		\qquad
		\varSigma_E=
		{W}_E+\varPhi_E+
		\tau^2\bm\ell_E^{\mathrm B}\bm\ell_E^{\mathrm B\top}.
	\end{equation}
	Two features of \eqref{eq:condmodel} determine the structure of the estimation algorithm. First, $\varSigma_E$ depends on $\bm\psi$ and, through the loadings of the MI cells, on $\alpha_1$, but it does not depend on $\bm\xi$, $\gS$ or $\vS$; the matrix ${Z}_E$ depends on $\gS$ and $\alpha_1$. Second, since the between-event and within-event terms and the measurement errors of different earthquakes are independent, the vectors $\bm y_1,\ldots,\bm y_N$ are independent conditionally on $\bdSS$. They are not independent marginally, because the same site amplification term enters all of them.

	In the models without the site amplification term, \eqref{eq:condmodel} becomes $\bm y_E\sim N({X}_E\bm\xi,\varSigma_E)$, independently across earthquakes. In \mdl{1DS} and \mdl{1DS+S2S}, all the observations are station records, all the loadings in Table~\ref{tab:app-loadings} are equal to one, except $\ell^{\PSmA}_{Ej}=0$, and the covariance matrix reduces to
	\[
	(\varSigma_E)_{jj'}=v^2_{\PGA}\,\M\bigl(D_{S_{Ej},S_{Ej'}};\thW\bigr)+\phi^2_{\PGA}\,\mathbbm 1(j=j')+\tau^2.
	\]

	\FloatBarrier
	\section{Likelihood and ECM algorithm}\label{app:em}

	The parameters are estimated by maximum likelihood. The between-event and within-event terms have already been integrated out in \eqref{eq:condmodel}. Since the model is Gaussian, the site amplification term could be integrated out in the same way, but the resulting covariance matrix would couple all the $m=\sum_E m_E$ observations of the catalogue (6246 in \mdl{3DS+S2S}), because the same sites are observed in different earthquakes. We therefore treat $\bdSS$ as missing data and maximise the likelihood with an expectation--conditional maximisation (ECM) algorithm \citep{dempster1977,meng1993}. Conditionally on $\bdSS$, the earthquakes are independent, so that all the computations involve only the $m_E\times m_E$ matrices $\varSigma_E$ and $N_S\times N_S$ matrices.

	Section~\ref{app:loglik} derives the observed-data log-likelihood, which is the function being maximised and is used to monitor convergence. Section~\ref{app:estep} gives the complete-data log-likelihood and the E-step, and Section~\ref{app:cm} the conditional maximisation (CM) steps. Section~\ref{app:algorithm} summarises one iteration of the algorithm, the stopping rule and the starting values, and explains how the algorithm reduces for the models without the site amplification term. Section~\ref{app:profile} describes the profile likelihood used to choose $\thS$.

	\subsection{Observed-data log-likelihood}\label{app:loglik}

	Let $\bm y$, ${X}$ and ${Z}$ be obtained by stacking $\bm y_E$, ${X}_E$ and ${Z}_E$ by rows over $E=1,\ldots,N$, and let $\varSigma=\operatorname{blockdiag}(\varSigma_1,\ldots,\varSigma_N)$. By \eqref{eq:condmodel}, $\bm y\mid\bdSS\sim N({X}\bm\xi+{Z}\bdSS,\varSigma)$. Since $\bdSS\sim N(\bm 0,\vS\CS)$, the marginal distribution of the observations is
	\begin{equation}\label{eq:marginal}
		\bm y\sim
		N\bigl({X}\bm\xi,\;\varSigma+\vS{Z}\CS{Z}^\top\bigr).
	\end{equation}
	The observed-data log-likelihood $\mathcal L(\Psi)$ is the logarithm of the density of \eqref{eq:marginal}. Its direct evaluation requires the $m\times m$ matrix $\varSigma+\vS{Z}\CS{Z}^\top$, which is not block diagonal. Two standard identities reduce the computations to the blocks $\varSigma_E$ and to one $N_S\times N_S$ matrix. Let $\varOmega_E=\varSigma_E^{-1}$ and $\bm e_E=\bm y_E-{X}_E\bm\xi$, and define
	\begin{equation}\label{eq:Qc}
		{Q}=
		\frac{\CS^{-1}}{\vS}
		+\sum_{E=1}^N{Z}_E^\top\varOmega_E{Z}_E,
		\qquad
		\bm c=
		\sum_{E=1}^N{Z}_E^\top\varOmega_E\bm e_E.
	\end{equation}
	Since $\varSigma$ is block diagonal, ${Q}=(\vS\CS)^{-1}+{Z}^\top\varSigma^{-1}{Z}$ and $\bm c={Z}^\top\varSigma^{-1}\bm e$, with $\bm e=\bm y-{X}\bm\xi$. The matrix determinant lemma gives
	\[
	\bigl|\varSigma+\vS{Z}\CS{Z}^\top\bigr|
	=
	|\varSigma|\,\bigl|\vS\CS\bigr|\,|{Q}|
	=
	(\vS)^{N_S}\,|\CS|\,|{Q}|\prod_{E=1}^N|\varSigma_E|,
	\]
	and the Woodbury identity,
	\[
	\bigl(\varSigma+\vS{Z}\CS{Z}^\top\bigr)^{-1}
	=
	\varSigma^{-1}-\varSigma^{-1}{Z}{Q}^{-1}{Z}^\top\varSigma^{-1},
	\]
	gives
	\[
	\bm e^\top
	\bigl(\varSigma+\vS{Z}\CS{Z}^\top\bigr)^{-1}\bm e
	=
	\sum_{E=1}^N\bm e_E^\top\varOmega_E\bm e_E
	-\bm c^\top{Q}^{-1}\bm c.
	\]
	Hence, the observed-data log-likelihood is
	\begin{equation}\label{eq:loglik}
		\begin{split}
			\mathcal L(\Psi)=-\frac12\Bigl\{
			&m\log(2\pi)
			+\sum_{E=1}^N\log|\varSigma_E|
			+N_S\log\vS
			+\log|\CS|
			+\log|{Q}|\\
			&+\sum_{E=1}^N\bm e_E^\top\varOmega_E\bm e_E
			-\bm c^\top{Q}^{-1}\bm c
			\Bigr\}.
		\end{split}
	\end{equation}
	All the inverses and determinants in \eqref{eq:loglik} are computed from the Cholesky factors of the matrices $\varSigma_E$ and ${Q}$. In the models without the site amplification term, the observations of different earthquakes are independent, and the log-likelihood is
	\begin{equation}\label{eq:loglik-nofield}
	\mathcal L(\Psi)=
	-\frac12\left\{
	m\log(2\pi)
	+\sum_{E=1}^N\log|\varSigma_E|
	+\sum_{E=1}^N\bm e_E^\top\varOmega_E\bm e_E
	\right\}.
	\end{equation}

	\subsection{Complete-data log-likelihood and E-step}\label{app:estep}

	The complete data are $(\bm y,\bdSS)$. Their log-density is the sum of the log-density of $\bm y$ given $\bdSS$, given by \eqref{eq:condmodel}, and of the log-density of $\bdSS$:
	\begin{equation}\label{eq:Lc}
		\begin{split}
			\mathcal L_c(\Psi)=
			&-\frac12\sum_{E=1}^N
			\Bigl\{
			m_E\log(2\pi)+\log|\varSigma_E|
			+(\bm e_E-{Z}_E\bdSS)^\top
			\varOmega_E(\bm e_E-{Z}_E\bdSS)
			\Bigr\}\\
			&-\frac12
			\Bigl\{
			N_S\log(2\pi)+N_S\log\vS+\log|\CS|
			+v^{-2}_{\mathrm{S2S}}\bdSS^\top\CS^{-1}\bdSS
			\Bigr\}.
		\end{split}
	\end{equation}
	The first line depends on $\bm\xi$, $\bm\psi$, $\gS$ and $\alpha_1$, and the second line depends only on $\vS$.

	\paragraph{E-step.} Let $\Psi^{(t)}$ denote the value of the parameters at iteration $t$. The E-step computes the conditional distribution of $\bdSS$ given the data $\D$ under $\Psi^{(t)}$. As a function of $\bdSS$, \eqref{eq:Lc} is equal to $-\frac12\bigl(\bdSS^\top{Q}\bdSS-2\bm c^\top\bdSS\bigr)$ plus terms that do not depend on $\bdSS$, with ${Q}$ and $\bm c$ as in \eqref{eq:Qc}. Since $(\bm y,\bdSS)$ is jointly Gaussian, it follows that
	\begin{equation}\label{eq:condS2S}
		\bdSS\mid\D
		\sim N\bigl(\hbdSS,\varLambda\bigr),
		\qquad
		\hbdSS=\mathbb E_{\Psi^{(t)}}\bigl(\bdSS\mid\D\bigr)={Q}^{-1}\bm c,
		\qquad
		\varLambda=\mathbb V_{\Psi^{(t)}}\bigl(\bdSS\mid\D\bigr)={Q}^{-1},
	\end{equation}
	where ${Q}$ and $\bm c$ are evaluated at $\Psi^{(t)}$. The Cholesky factor of ${Q}$ computed for \eqref{eq:loglik} also gives $\hbdSS$ and $\varLambda$.

	The expected complete-data log-likelihood is $\mathcal Q(\Psi\mid\Psi^{(t)})=\mathbb E_{\Psi^{(t)}}\{\mathcal L_c(\Psi)\mid\D\}$. Since \eqref{eq:Lc} is quadratic in $\bdSS$, it requires only the first two conditional moments of $\bdSS$, namely $\hbdSS$ and $\varLambda+\hbdSS\hbdSS^\top$. For each earthquake, let
	\[
	{T}_E
	=
	\mathbb E_{\Psi^{(t)}}\bigl\{
	(\bm e_E-{Z}_E\bdSS)
	(\bm e_E-{Z}_E\bdSS)^\top
	\mid\D
	\bigr\}
	=
	(\bm e_E-{Z}_E\hbdSS)(\bm e_E-{Z}_E\hbdSS)^\top
	+{Z}_E\varLambda{Z}_E^\top
	\]
	be the conditional second-moment matrix of the residuals of earthquake $E$ after removing the site amplification term. Then
	\begin{equation}\label{eq:Qfun}
		\begin{split}
			\mathcal Q(\Psi\mid\Psi^{(t)})=
			&-\frac12\sum_{E=1}^N
			\Bigl\{
			m_E\log(2\pi)+\log|\varSigma_E|
			+\tr\bigl(\varOmega_E{T}_E\bigr)
			\Bigr\}\\
			&-\frac12
			\Bigl[
			N_S\log(2\pi)+N_S\log\vS+\log|\CS|
			+v^{-2}_{\mathrm{S2S}}\tr\bigl\{\CS^{-1}\bigl(\varLambda+\hbdSS\hbdSS^\top\bigr)\bigr\}
			\Bigr].
		\end{split}
	\end{equation}
	In \eqref{eq:Qfun}, $\hbdSS$ and $\varLambda$ are fixed at their values under $\Psi^{(t)}$, while $\bm e_E$, ${Z}_E$ and $\varSigma_E$ are functions of $\Psi$. In particular, ${T}_E$ depends on $\bm\xi$, $\gS$ and $\alpha_1$, and $\varSigma_E$ depends on $\bm\psi$ and $\alpha_1$.

	\subsection{Conditional maximisation steps}\label{app:cm}

	The maximisation of \eqref{eq:Qfun} over all the parameters has no closed form, because $\bm\psi$ and $\alpha_1$ enter $\varSigma_E$ nonlinearly. Following \citet{meng1993}, we replace it by a sequence of conditional maximisations, each over a block of parameters with the other parameters held fixed. We use four blocks: (i) the variance $\vS$ of the site amplification term; (ii) the regression parameters $\bm\xi$ and the site loading $\gS$; (iii) the covariance parameters $\bm\psi$; and (iv) the intensity slope $\alpha_1$. The blocks are chosen so that the conditional maximisation over (ii) has a closed form, and those over (i) and (iv) are one-dimensional.

	\paragraph{Step (i): variance of the site amplification term.} Maximising \eqref{eq:Qfun} over $\vS$ would give the closed-form update $\vS=\tr\{\CS^{-1}(\varLambda+\hbdSS\hbdSS^\top)\}/N_S$. Instead, we maximise the observed-data log-likelihood \eqref{eq:loglik} over $\vS$, with the other parameters held fixed. This is a step of the expectation--conditional maximisation either (ECME) algorithm \citep{liu1994}, and it avoids the slow convergence of the expectation--maximisation (EM) update of the variance of a latent variable. Since the matrices $\varSigma_E$ do not depend on $\vS$, only ${Q}$ changes with $\vS$, and each evaluation of \eqref{eq:loglik} requires one Cholesky factorisation of an $N_S\times N_S$ matrix. The maximisation uses Brent's method on $\log\vS$, over an interval of $\pm2.5$ around the current value. This step is carried out before the E-step, so that $\hbdSS$ and $\varLambda$ are computed at the updated value of $\vS$.

	\paragraph{Step (ii): regression parameters and site loading.} For fixed $\bm\psi$ and $\alpha_1$, the matrices $\varSigma_E$ are fixed, and the first line of \eqref{eq:Qfun} is a quadratic function of $(\bm\xi,\gS)$, because $\bm e_E$ is linear in $\bm\xi$ and ${Z}_E\bdSS$ is linear in $\gS$. We maximise it jointly over $(\bm\xi,\gS)$, using the parameter-expanded version of this step \citep{liu1998}, which also rescales the site amplification term and speeds up convergence.

	Write the vector of site loadings as $\bm\ell^{\mathrm{S2S}}_E=\bm\ell^{\circ}_E+\gS\bm p_E$, where $\bm p_E$ is the indicator vector of the smartphone rows, and $\bm\ell^{\circ}_E$ is equal to $\bm\ell^{\mathrm{S2S}}_E$ in the station and felt-report rows (with entries one and $\alpha_1$) and to zero in the smartphone rows. In the expanded model, the term ${Z}_E\bdSS$ of \eqref{eq:condmodel} is replaced by
	\[
	a\,\bm g_{E1}+z\,\bm g_{E2},
	\qquad
	\bm g_{E1}=\operatorname{diag}\bigl(\bm\ell^{\circ}_E\bigr){H}_E\bdSS,
	\qquad
	\bm g_{E2}=\operatorname{diag}(\bm p_E){H}_E\bdSS,
	\]
	where $a$ and $z$ are free coefficients and the distribution of $\bdSS$ is not changed. The original model corresponds to $a=1$ and $z=\gS$. Let $\varGamma_E=(\bm g_{E1},\bm g_{E2})$ and $\bm\kappa=(a,z)^\top$, so that the mean of $\bm y_E$ given $\bdSS$ is ${X}_E\bm\xi+\varGamma_E\bm\kappa$. The expected complete-data log-likelihood of the expanded model is quadratic in $(\bm\xi,\bm\kappa)$, and its maximiser solves the normal equations
	\[
	\sum_{E=1}^N
	\begin{bmatrix}
		{X}_E^\top\varOmega_E{X}_E
		&
		{X}_E^\top\varOmega_E\,\mathbb E(\varGamma_E\mid\D)\\
		\mathbb E(\varGamma_E\mid\D)^\top\varOmega_E{X}_E
		&
		\mathbb E(\varGamma_E^\top\varOmega_E\varGamma_E\mid\D)
	\end{bmatrix}
	\begin{bmatrix}
		\bm\xi\\
		\bm\kappa
	\end{bmatrix}
	=
	\sum_{E=1}^N
	\begin{bmatrix}
		{X}_E^\top\varOmega_E\bm y_E\\
		\mathbb E(\varGamma_E\mid\D)^\top\varOmega_E\bm y_E
	\end{bmatrix},
	\]
	where the conditional expectations are taken under $\Psi^{(t)}$. They follow from \eqref{eq:condS2S}: with $\bm\mu_{E1}=\bm\ell^{\circ}_E$, $\bm\mu_{E2}=\bm p_E$ and $\circ$ the elementwise product,
	\[
	\mathbb E(\bm g_{Ek}\mid\D)
	=
	\bm\mu_{Ek}\circ({H}_E\hbdSS),
	\qquad
	\mathbb E(\bm g_{Ek}^\top\varOmega_E\bm g_{El}\mid\D)
	=
	\bm\mu_{Ek}^\top
	\Bigl\{
	\varOmega_E\circ
	\bigl[{H}_E(\varLambda+\hbdSS\hbdSS^{\top}){H}_E^\top\bigr]
	\Bigr\}
	\bm\mu_{El},
	\]
	for $k,l\in\{1,2\}$. Since
	\[
	a\,\bm g_{E1}+z\,\bm g_{E2}=\operatorname{diag}\bigl(\bm\ell^{\circ}_E+(z/a)\,\bm p_E\bigr){H}_E\,(a\bdSS)
	\qquad\text{and}\qquad
	a\bdSS\sim N(\bm 0,a^2\vS\CS),
	\]
	the expanded model with coefficients $(a,z)$ is the original model with site loading $z/a$ and variance $a^2\vS$. We therefore map the solution back to the original parameters by
	\[
	\gS\leftarrow z/a,
	\qquad
	\vS\leftarrow a^2\vS,
	\qquad
	\hbdSS\leftarrow a\hbdSS,
	\qquad
	\varLambda\leftarrow a^2\varLambda,
	\]
	where the last two updates give the conditional moments of the rescaled field $a\bdSS$.

	This step changes with the model as follows. In \mdl{1DS+S2S} there are no smartphone rows, so that $\bm\kappa=a$ and $\gS$ does not appear: the step updates $\bm\beta_{\PGA}$ and rescales the site amplification term. In \mdl{2DS+S2S}, $\bm\ell^\circ_E$ is the indicator of the station rows, and in \mdl{3DS+S2S} it also has entries $\alpha_1$ in the felt-report rows. In the models without the site amplification term, the step is the generalised least-squares estimator
	\[
	\bm\xi=
	\left(\sum_{E=1}^N{X}_E^\top\varOmega_E{X}_E\right)^{-1}
	\sum_{E=1}^N{X}_E^\top\varOmega_E\bm y_E,
	\]
	which maximises \eqref{eq:loglik-nofield} over $\bm\xi$ for fixed $\bm\psi$ and $\alpha_1$.

	\paragraph{Step (iii): covariance parameters.} With $\bm\xi$, $\gS$ and $\alpha_1$ held at their current values, and $\hbdSS$ and $\varLambda$ rescaled as in step (ii), the matrices ${T}_E$ are fixed. The only part of \eqref{eq:Qfun} that depends on $\bm\psi$ is then
	\begin{equation}\label{eq:Qpsi}
		\mathcal Q_{\psi}(\bm\psi)=
		-\frac12\sum_{E=1}^N
		\Bigl\{
		\log|\varSigma_E(\bm\psi)|
		+
		\tr\bigl(\varSigma_E(\bm\psi)^{-1}{T}_E\bigr)
		\Bigr\},
	\end{equation}
	which has the form of a sum of Gaussian log-likelihoods in which ${T}_E$ plays the role of the sample second-moment matrix of earthquake $E$. The parameters in $\bm\psi$ are those of the model in Table~\ref{tab:variants}: $(v^2_{\PGA},\thW,\tau^2)$ in \mdl{1DS} and \mdl{1DS+S2S}, $(v^2_{\PGA},v^2_{\PSmA},\rho,\thW,\phi^2_{\PSmA},\tau^2,\gB)$ in \mdl{2DS} and \mdl{2DS+S2S}, and all the entries of $\bm\psi$ in \mdl{3DS} and \mdl{3DS+S2S}. We maximise \eqref{eq:Qpsi} with the L-BFGS-B algorithm, with at most 30 iterations. The variances and the range $\thW$ are optimised on the logarithmic scale, $\rho$ through its inverse hyperbolic tangent, and $\gB$ without transformation. The new value is accepted only if it increases \eqref{eq:Qpsi}. In the models without the site amplification term, ${T}_E=\bm e_E\bm e_E^\top$, and \eqref{eq:Qpsi} coincides with the log-likelihood \eqref{eq:loglik-nofield} up to a constant.

	\paragraph{Step (iv): intensity slope.} This step is carried out only in \mdl{3DS} and \mdl{3DS+S2S}. The slope $\alpha_1$ enters the design matrix ${X}_E$ and the loadings of the MI cells (Table~\ref{tab:app-loadings}), and therefore both ${T}_E$ and $\varSigma_E$. With $\bm\xi$, $\gS$, $\bm\psi$, $\hbdSS$ and $\varLambda$ held fixed, we maximise the first line of \eqref{eq:Qfun} over $\alpha_1$, which is the only part that depends on it. We use Brent's method over the interval $[\alpha_1-0.75,\alpha_1+0.75]$ centred at the current value, recomputing ${T}_E$ and $\varSigma_E$ at each trial value. The new value is accepted only if it increases the objective function.

	\subsection{The algorithm}\label{app:algorithm}

	Starting from the initial values $\Psi^{(0)}$, iteration $t=0,1,\ldots$ of the algorithm consists of the following operations.
	\begin{enumerate}
		\item Compute $\varSigma_E$ and $\varOmega_E$, $E=1,\ldots,N$, at the current values of $\bm\psi$ and $\alpha_1$.
		\item Step (i): update $\vS$.
		\item E-step: compute $\hbdSS$ and $\varLambda$ from \eqref{eq:condS2S}, and the log-likelihood $\mathcal L(\Psi^{(t)})$ from \eqref{eq:loglik}. Stop if $\mathcal L(\Psi^{(t)})-\mathcal L(\Psi^{(t-1)})<10^{-3}$.
		\item Step (ii): update $\bm\xi$ and $\gS$, and rescale $\vS$, $\hbdSS$ and $\varLambda$.
		\item Step (iii): update $\bm\psi$.
		\item Step (iv): update $\alpha_1$.
	\end{enumerate}
	In the models without the site amplification term there are no missing data: operations (b) and (c) reduce to the computation of \eqref{eq:loglik-nofield}, and operations (d)--(f) maximise the log-likelihood itself over $\bm\xi$, $\bm\psi$ and $\alpha_1$ in turn. The algorithm then reduces to a conditional maximisation algorithm \citep{meng1993}.

	The algorithm does not decrease the observed-data log-likelihood from one iteration to the next. Step (i) maximises it directly; step (ii) is a parameter-expanded conditional maximisation of the expected complete-data log-likelihood \citep{liu1998}; and steps (iii) and (iv) accept a new value only if it increases the expected complete-data log-likelihood. These properties imply that $\mathcal L(\Psi^{(t)})$ does not decrease with $t$ \citep{meng1993,liu1994}. We also check this property numerically: a decrease of $\mathcal L$ larger than $10^{-5}|\mathcal L|$ stops the algorithm with an error. The algorithm stops when the increase of $\mathcal L$ is smaller than $10^{-3}$, or after 400 iterations for the complete catalogue and 80 iterations in each validation fold.

	\paragraph{Starting values.} For the complete-catalogue fits, the regression coefficients are initialised by ordinary least squares on the station and smartphone observations. In \mdl{3DS} and \mdl{3DS+S2S}, the initial values of $\alpha_0$ and $\alpha_1$ are obtained by regressing the MI cell means on the isotropic decay of the stations, evaluated at the centres of the cells. Let $s^2_{\PGA}$ and $s^2_{\PSmA}$ be the variances of the station and smartphone residuals of these regressions. The initial values of the variances are
	\[
	v^2_{\PGA}=s^2_{\PGA}/2,
	\qquad
	v^2_{\PSmA}=s^2_{\PSmA}/2,
	\qquad
	\phi^2_{\PSmA}=0.3\,s^2_{\PSmA},
	\qquad
	\vS=0.4\,s^2_{\PGA}.
	\]
	The between-event variance $\tau^2$ is initialised at the variance across earthquakes of the mean station residual of each earthquake, and $\phi^2_{\MI}$ at the larger of $0.5$ and the residual variance of the intensity regression. Finally, $\thW=2$~km, $\rho=0.3$ and $\gS=\gB=0.5$. The fits in the validation folds are initialised as described in Section~\ref{app:fold}.

	\subsection{Profile likelihood of the range of the site amplification term}\label{app:profile}

	For each value of $\thS$ on a grid, all the other parameters of \mdl{1DS+S2S} are estimated with the algorithm above. Let $\mathcal L_p(\thS)$ denote the resulting maximised log-likelihood. The 95\% profile likelihood interval contains the values of $\thS$ such that
	\[
	\max\mathcal L_p-\mathcal L_p(\thS)
	\le
	\frac{\chi^2_{1;0.95}}{2}
	=
	1.92,
	\]
	and its endpoints are obtained by linear interpolation between grid points. To test a given value of the range, the likelihood-ratio statistic $2\{\max\mathcal L_p-\mathcal L_p(\thS)\}$ is compared with a $\chi^2_1$ distribution.

	\FloatBarrier
	\section{GMF and ShakeMap prediction}\label{app:pred}

	This section derives the predictors of Section~\ref{sec:predictors}, \eqref{eq:GMF_prediction}--\eqref{eq:intensity_prediction}. All the predictors are plug-in predictors: the parameters are fixed at their estimates $\hat\Psi$, and the site amplification term at its conditional mean $\hbdSS$. In the validation, $\hat\Psi$ and $\hbdSS$ are replaced by $\hat\Psi^{(-E)}$ and $\hbdSS^{(-E)}$ of Section~\ref{app:fold}. Section~\ref{app:pred-s2s} gives the site amplification term at any site, which enters both the GMF and the ShakeMap. Section~\ref{app:pred-pga} derives the GMF and the ShakeMap of $\log_{10}$ PGA, and Section~\ref{app:pred-mi} the intensity map. In the models without the site amplification term, $\hbdSS=\bm 0$ and $\hdSS_S=0$ at every site.

	\subsection{Site amplification term at a site}\label{app:pred-s2s}

	If the site $S$ belongs to the set $\mathcal S$ of Section~\ref{app:obs}, $\hdSS_S$ is the corresponding entry of $\hbdSS$. This is the case for the target stations of the validation. For a site $S\notin\mathcal S$, such as a point of the grid of a map, let $\bm k_S$ be the vector with entries $(\bm k_S)_l=\M(D_{S,S_l};\thS)$, $l=1,\ldots,N_S$. The vector $(\dSS_S,\bdSS^\top)^\top$ is Gaussian with $\Cov(\dSS_S,\bdSS)=\vS\bm k_S^\top$, so that $\mathbb E(\dSS_S\mid\bdSS)=\bm k_S^\top\CS^{-1}\bdSS$. Since the observations depend on the site amplification term only through $\bdSS$, the law of iterated expectations gives
	\[
	\hdSS_{S}
	=
	\mathbb E_{\hat\Psi}\bigl(\dSS_{S}\mid\D\bigr)
	=
	\bm k_S^\top\CS^{-1}\hbdSS.
	\]
	This kriging formula gives the site amplification term on the prediction grid, as in Figure~\ref{fig:fields} and in the GMF of Figure~\ref{fig:example}A.

	\subsection{PGA at a target site}\label{app:pred-pga}

	Let $S_\ast$ be the target site and $E$ the earthquake. By \eqref{eq:station}, the $\log_{10}$ PGA that a station at $S_\ast$ would record is
	\[
	\log_{10}\bigl[Y_{\PGA,ES_\ast}\bigr]=
	\bm x_{ES_\ast}^\top\bm\beta_{\PGA}
	+\dSS_{S_\ast}
	+\varepsilon_{ES_\ast}
	+\dInst_{\PGA,ES_\ast},
	\qquad
	\varepsilon_{ES_\ast}=\dB_E+\dW_{\PGA,ES_\ast},
	\]
	where $\varepsilon_{ES_\ast}$ collects the two terms that are specific to earthquake $E$.

	\paragraph{GMF.} Before any observation of earthquake $E$ is available, the conditional mean of $\varepsilon_{ES_\ast}$ is zero, and the predictor is
	\[
	\log_{10}\bigl[\widehat Y^{\mathrm{GMF}}_{\PGA,ES_\ast}\bigr]
	=
	\bm x_{ES_\ast}^\top\hat{\bm\beta}_{\PGA}
	+\hdSS_{S_\ast},
	\]
	which is \eqref{eq:GMF_prediction}.

	\paragraph{ShakeMap.} Let $\bm y_E$ contain the observations of earthquake $E$ in $\D_E$. In the validation, these are the retained station records, that is, those not in $\mathcal R_{S_\ast,R}$, and, depending on the model, the smartphone and MI cell means. With the regression parameters and the site amplification term fixed at their estimates, define the residuals
	\[
	\bm u_E=
	\bm y_E-{X}_E\hat{\bm\xi}
	-{Z}_E\hbdSS.
	\]
	Under the plug-in model, \eqref{eq:condmodel} gives $\bm u_E\sim N(\bm 0,\varSigma_E)$, since the residuals contain only the between-event and within-event terms and the measurement errors. The vector $(\varepsilon_{ES_\ast},\bm u_E^\top)^\top$ is jointly Gaussian. Using the loadings of Table~\ref{tab:app-loadings}, the covariance $\Cov(\varepsilon_{ES_\ast},u_{Ej})$ between $\varepsilon_{ES_\ast}$ and the $j$th residual, observed at site $S_{Ej}$, is
	\[
	(\bm\Sigma_{E,S_\ast})_j
	=
	\underbrace{\tau^2\ell^{\mathrm B}_{Ej}}_{\text{between-event}}
	+
	\underbrace{\bigl(\ell^{\PGA}_{Ej}v^2_{\PGA}+
	\ell^{\PSmA}_{Ej}\rho v_{\PGA}v_{\PSmA}\bigr)
	\M\bigl(D_{S_\ast,S_{Ej}};\thW\bigr)}_{\text{within-event}}.
	\]
	No measurement error term appears, because the target is a different instrument from every observation in $\bm y_E$, including an observation at the same site. The conditional mean of a Gaussian vector gives
	\[
	\mathbb E_{\hat\Psi}\bigl(\varepsilon_{ES_\ast}\mid\D_E\bigr)
	=
	\bm\Sigma_{E,S_\ast}\varSigma_E^{-1}\bm u_E,
	\]
	and the ShakeMap \eqref{eq:shakemap} is
	\[
	\log_{10}\bigl[\widehat Y^{\mathrm{SM}}_{\PGA,ES_\ast}\bigr]
	=
	\bm x_{ES_\ast}^\top\hat{\bm\beta}_{\PGA}
	+\hdSS_{S_\ast}
	+\bm\Sigma_{E,S_\ast}\varSigma_E^{-1}\bm u_E.
	\]
	The first two terms are the GMF, and the third is the correction given by the observations of earthquake $E$. It is a kriging predictor with a component common to all the observations of the earthquake \citep{cressie1993}: through the between-event term, every observation of $E$ informs the prediction, while the weight of the within-event term decreases with the distance from $S_\ast$. Under the plug-in model, this is the minimum mean squared error predictor, and its conditional variance is
	\[
	\mathbb V_{\hat\Psi}\bigl(\log_{10}[Y_{\PGA,ES_\ast}]\mid\D_E\bigr)
	=
	v^2_{\PGA}+\tau^2+\phi^2_{\PGA}
	-\bm\Sigma_{E,S_\ast}\varSigma_E^{-1}\bm\Sigma_{E,S_\ast}^\top.
	\]
	This variance does not include the uncertainty in the estimates of the parameters and of the site amplification term.

	The predictor changes with the model only through the rows of $\bm y_E$, ${X}_E$, ${Z}_E$ and $\varSigma_E$. In \mdl{1DS} and \mdl{1DS+S2S}, all the observations are station records, and $(\bm\Sigma_{E,S_\ast})_j=\tau^2+v^2_{\PGA}\M(D_{S_\ast,S_{Ej}};\thW)$. In the models with PSmA, the PSmA cells inform $\dW_{\PGA,ES_\ast}$ through the correlation $\rho$ and $\dB_E$ through the loading $\gB$. In the models with MI reports, cells inform both terms through the slope $\alpha_1$.

	As a numerical check, the vector $\bm\Sigma_{E,S_\ast}$ was compared with the corresponding entries of the covariance matrix of an augmented earthquake containing the target station, built with the same code as $\varSigma_E$. The diagonal entry of the target, which contains its measurement error, is excluded from this comparison.

	\subsection{Intensity at a target site}\label{app:pred-mi}

	This prediction is available only in \mdl{3DS} and \mdl{3DS+S2S}, the models that contain $\alpha_0$ and $\alpha_1$. By \eqref{eq:felt}, the mean intensity of a MI cell with centre $S_\ast$ is
	\[
	Y_{\MI,ES_\ast}
	=
	\alpha_0+
	\alpha_1
	\bigl(
	\bm x_{ES_\ast}^\top\bm\beta_{\PGA}
	+\dSS_{S_\ast}+\varepsilon_{ES_\ast}
	\bigr)
	+\dInst_{\MI,ES_\ast}.
	\]
	Its earthquake-specific part is $\alpha_1\varepsilon_{ES_\ast}$, whose covariance with the residuals $\bm u_E$ is $\alpha_1\bm\Sigma_{E,S_\ast}$. Since $\dInst_{\MI,ES_\ast}$ has mean zero and is independent of the observations, the plug-in predictor is
	\[
	\widehat Y_{\MI,ES_\ast}
	=
	\hat\alpha_0+
	\hat\alpha_1
	\bigl(
	\bm x_{ES_\ast}^\top\hat{\bm\beta}_{\PGA}
	+\hdSS_{S_\ast}
	+\bm\Sigma_{E,S_\ast}\varSigma_E^{-1}\bm u_E
	\bigr)
	=
	\hat\alpha_0+\hat\alpha_1\log_{10}\bigl[\widehat Y^{\mathrm{SM}}_{\PGA,ES_\ast}\bigr],
	\]
	which is \eqref{eq:intensity_prediction}. Hence, for the same observations, the intensity map is an affine transformation of the ShakeMap of $\log_{10}$ PGA.

	\FloatBarrier
	\section{Intensity validation}\label{app:intensity}

	This section assesses the accuracy of the intensity maps. We validate \mdl{3DS+S2S}, the model used to produce the maps of Section~\ref{sec:operational}. Since the target of the prediction is the mean intensity of the MI cells rather than the PGA at a station, the validation holds out one earthquake at a time instead of one station at a time: the MI cell means of the held-out earthquake are predicted from its station records and PSmA cell means. No exclusion radius is used, since the stations are not the target of the prediction.

	\paragraph{Fits.} For each of the 34 earthquakes $E$, the model is estimated on the other 33 earthquakes with the algorithm of Section~\ref{app:em}, starting from the complete-catalogue estimates and with at most 80 iterations. As in Section~\ref{app:fold}, $\hat{\bm\xi}^{(-E)}$ and $\hbdSS^{(-E)}$ are then obtained from the mixed-model equations \eqref{eq:mme} at the final parameter values. The MI cells of $E$ belong to the set $\mathcal S$. For a cell that is observed in no other earthquake, the corresponding entry of $\hbdSS^{(-E)}$ depends only on the observations at other sites, and is the kriging prediction of Section~\ref{app:pred-s2s}.

	\paragraph{Predictions.} Let $\mathcal O_E$ index the station records and PSmA cell means of earthquake $E$, and $\mathcal I_E$ its MI cell means. For an index set $\mathcal J$, let $\bm y_{\mathcal J}$, ${X}_{\mathcal J}$ and ${Z}_{\mathcal J}$ denote the corresponding rows of $\bm y_E$, ${X}_E$ and ${Z}_E$, and $\varSigma_E[\mathcal J,\mathcal J']$ the corresponding block of $\varSigma_E$, all evaluated at $\hat\Psi^{(-E)}$. The predictions of the MI cell are their conditional means given the observations in $\mathcal O_E$,
	\[
		\widehat{\bm y}_{\mathcal I_E}
		=
		{X}_{\mathcal I_E}\hat{\bm\xi}^{(-E)}
		+{Z}_{\mathcal I_E}\hbdSS^{(-E)}
		+
		\varSigma_E[\mathcal I_E,\mathcal O_E]\,
		\varSigma_E[\mathcal O_E,\mathcal O_E]^{-1}
		\bigl(
		\bm y_{\mathcal O_E}
		-{X}_{\mathcal O_E}\hat{\bm\xi}^{(-E)}
		-{Z}_{\mathcal O_E}\hbdSS^{(-E)}
		\bigr).
	\]
	The off-diagonal block $\varSigma_E[\mathcal I_E,\mathcal O_E]$ does not contain measurement errors, so that, for each cell, this is the intensity predictor of Section~\ref{app:pred-mi} with $\D_E$ given by the observations in $\mathcal O_E$. The first two terms are equal to $\hat\alpha_0+\hat\alpha_1(\bm x_{ES}^\top\hat{\bm\beta}_{\PGA}+\hdSS_S)$ at a cell with centre $S$.

	The MI reports of the held-out earthquake are therefore used neither in the estimation nor in the prediction. The accuracy is summarised by the RMSE over all the 1150 cell--earthquake observations and by the RMSE of each earthquake.

	\paragraph{Results.}
    
\begin{figure}[htbp]
		\centering
		\includegraphics[width=0.65\textwidth]{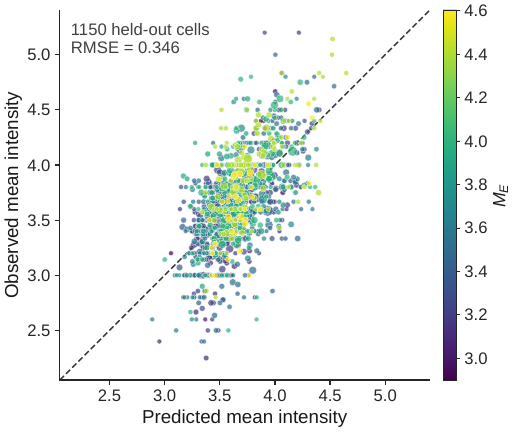}
		\caption{Predicted and observed mean intensities for 1150 MI cell--earthquake observations under leave-one-earthquake-out validation. Predictions condition on PGA and PSmA of the held-out earthquake. Marker size increases with the number of reports in a cell.}
		\label{fig:int-scatter}
	\end{figure}

    The out-of-sample RMSE over all the earthquakes is $0.35$ intensity units. The median of the RMSEs for each earthquake is $0.33$, and these RMSEs vary between $0.13$ and $0.51$. The correlation between the predicted and observed mean intensity at the cell level is $0.62$; see Figure~\ref{fig:int-scatter}.
    
\begin{figure}[htbp]
		\centering
		\includegraphics[width=0.65\textwidth]{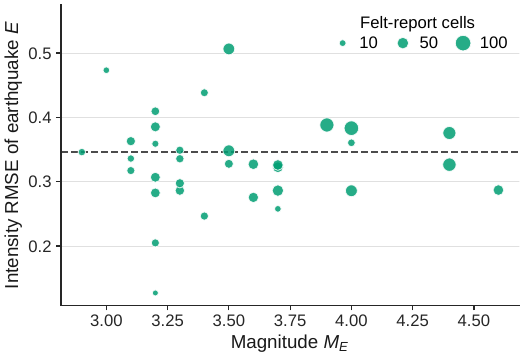}
		\caption{Per-earthquake intensity prediction RMSE as a function of magnitude. Marker size increases with the number of cells, and the dashed line indicates the pooled RMSE.}
		\label{fig:int-event}
	\end{figure}

    We also examine whether the accuracy of the predicted intensities depends on the magnitude of the earthquake. The correlation between the per-earthquake RMSE and magnitude is $-0.01$ ($p=0.95$), giving no evidence of a linear relation between these two quantities; see Figure~\ref{fig:int-event}. 
	
	\FloatBarrier
	\section{Estimation in the validation folds}\label{app:fold}

	This section describes how the estimates used in the validation of Section~\ref{sec:validation} are obtained. A fold is defined by a target station at site $S$ and an exclusion radius $R$. Let $\mathcal R_{S,R}$ be the set of station sites at distance at most $R$ from $S$, including $S$ itself. In the fold, the records of the stations in $\mathcal R_{S,R}$ are deleted from all the earthquakes, while the set of sites $\mathcal S$ of Section~\ref{app:obs} is not changed, so that the site amplification term remains defined at the deleted stations.

	\paragraph{Fits.} For each earthquake $E$ recorded at the target station, the model is estimated with the ECM algorithm of Section~\ref{app:em} on the other 33 earthquakes, with the records in $\mathcal R_{S,R}$ deleted. This gives the estimates $\hat\Psi^{(-E)}=(\hat{\bm\xi}^{(-E)},\hat{\bm\psi}^{(-E)},\hat{\bm\zeta}^{(-E)})$ of Section~\ref{sec:predictors}, which do not depend on any observation of earthquake $E$. Each model is therefore estimated 901 times for each exclusion radius, which gives 108\,120 fits over the six models, the five radii and the four analyses (the main analysis and the three sensitivity analyses of Section~\ref{app:sensitivity}).

	To reduce the computing time, the fits are initialised in two stages. In each fold, the model is first estimated on all the 34 earthquakes, starting from the complete-catalogue estimates. The fits on 33 earthquakes then start from the estimates of their fold. Each fit is allowed at most 80 iterations. All the 108\,120 fits on 33 earthquakes, which give the predictions, converge within this limit, with at most 68 iterations. Of the 4680 fits on 34 earthquakes, which are used only as starting values, two reach the limit (\mdl{3DS+S2S} at $R=3$~km, in two of the sensitivity analyses).

	\paragraph{Regression parameters and site amplification term.} After convergence, $\hat{\bm\xi}^{(-E)}$ and $\hbdSS^{(-E)}$ are recomputed at the final values of $\bm\psi$, $\gS$, $\alpha_1$ and $\vS$, so that they correspond exactly to these values. Let the sums below run over the 33 earthquakes $E'\neq E$, and let ${X}_{E'}$, ${Z}_{E'}$ and $\varOmega_{E'}$ be evaluated at the final parameter values. The two vectors solve Henderson's mixed-model equations \citep{henderson1975},
	\begin{equation}\label{eq:mme}
	\begin{bmatrix}
		{G} & {K}^\top\\
		{K} & {Q}
	\end{bmatrix}
	\begin{bmatrix}
		\bm\xi\\
		\bdSS
	\end{bmatrix}
	=
	\begin{bmatrix}
		\bm c_{\xi}\\
		\bm c_{\mathrm{S2S}}
	\end{bmatrix},
	\end{equation}
	where ${Q}$ is the matrix in \eqref{eq:Qc} and
	\begin{gather*}
		{G}=\sum_{E'\neq E}{X}_{E'}^\top\varOmega_{E'}{X}_{E'},
		\qquad
		{K}=\sum_{E'\neq E}{Z}_{E'}^\top\varOmega_{E'}{X}_{E'},
		\\
		\bm c_{\xi}=\sum_{E'\neq E}{X}_{E'}^\top\varOmega_{E'}\bm y_{E'},
		\qquad
		\bm c_{\mathrm{S2S}}=\sum_{E'\neq E}{Z}_{E'}^\top\varOmega_{E'}\bm y_{E'}.
	\end{gather*}
	The second block of \eqref{eq:mme} gives $\bdSS={Q}^{-1}(\bm c_{\mathrm{S2S}}-{K}\bm\xi)={Q}^{-1}\bm c$, with $\bm c$ as in \eqref{eq:Qc}, which is the conditional mean \eqref{eq:condS2S} of the site amplification term. Substituting it into the first block gives
	\[
	\hat{\bm\xi}^{(-E)}=
	\bigl({G}-{K}^\top{Q}^{-1}{K}\bigr)^{-1}
	\bigl(\bm c_{\xi}-{K}^\top{Q}^{-1}\bm c_{\mathrm{S2S}}\bigr),
	\qquad
	\hbdSS^{(-E)}=
	{Q}^{-1}\bigl(\bm c_{\mathrm{S2S}}-{K}\hat{\bm\xi}^{(-E)}\bigr).
	\]
	Here, $\hat{\bm\xi}^{(-E)}$ is the generalised least-squares estimator of $\bm\xi$ under the marginal model \eqref{eq:marginal}, and $\hbdSS^{(-E)}$ is the best linear unbiased predictor of $\bdSS$, both at the final parameter values. In the models without the site amplification term, $\hat{\bm\xi}^{(-E)}={G}^{-1}\bm c_{\xi}$ and $\hbdSS^{(-E)}=\bm 0$.

	\FloatBarrier
	\section{Two-way cluster-robust test}\label{app:test}

	This section describes the test used in Section~\ref{sec:test} to compare the predictive accuracy of two models. For a fixed exclusion radius $R$, let $\mathcal P$ be the set of the $n=901$ station--earthquake pairs $(E,S)$ of Section~\ref{sec:test}, and let $y_{ES}=\log_{10}[Y_{\PGA,ES}]$ be the held-out record and $\hat y^A_{ES}$ and $\hat y^B_{ES}$ its predictions by models $A$ and $B$, both GMF or both ShakeMap. The comparison is based on the paired differences of the squared prediction errors,
	\[
	d_{ES}=
	(y_{ES}-\hat y^B_{ES})^2
	-
	(y_{ES}-\hat y^A_{ES})^2,
	\qquad (E,S)\in\mathcal P.
	\]
	Their mean $\bar d$ is the difference between the mean squared errors of $B$ and $A$, so that positive values favour $A$. Since $\mathrm{RMSE}_A(R)<\mathrm{RMSE}_B(R)$ if and only if $\bar d>0$, a test of the null hypothesis that the expected value of $\bar d$ is zero is a test of equal predictive accuracy.

	\paragraph{Dependence.} The differences $d_{ES}$ are not independent, and their dependence has two sources. Differences at the same station $S$ share the local site conditions of $S$ and, in the models with the site amplification term, its prediction at $S$ from the same retained stations. Differences for the same earthquake $E$ share its between-event term. Pairing does not remove the second source, since
	\[
	d_{ES}=
	(\hat y^A_{ES}-\hat y^B_{ES})
	(2y_{ES}-\hat y^A_{ES}-\hat y^B_{ES}),
	\]
	and the second factor can contain a component common to all the records of the same earthquake. The two groupings are crossed, because each station records several earthquakes and each earthquake is recorded by several stations.

	\paragraph{Variance estimator.} Let $e_{ES}=d_{ES}-\bar d$. Following \citet{cameron2011}, the variance of $\bar d$ is estimated by
	\[
		\widehat V=
		\widehat V_{\mathrm{station}}
		+
		\widehat V_{\mathrm{eq}}
		-
		\widehat V_0,
	\]
	with
	\[
		\widehat V_{\mathrm{station}}
		=
		\frac{1}{n^2}
		\sum_{S}
		\Bigl(
		\sum_{E:(E,S)\in\mathcal P}e_{ES}
		\Bigr)^2,
		\qquad
		\widehat V_{\mathrm{eq}}
		=
		\frac{1}{n^2}
		\sum_{E}
		\Bigl(
		\sum_{S:(E,S)\in\mathcal P}e_{ES}
		\Bigr)^2,
		\qquad
		\widehat V_0=
		\frac{1}{n^2}\sum_{(E,S)\in\mathcal P}e_{ES}^2.
	\]
	The first two terms are the cluster-robust variance estimators with clusters defined by the 39 stations and by the 34 earthquakes, respectively. Since there is one prediction for each station--earthquake pair, the squared terms $e_{ES}^2$ are counted in both, and $\widehat V_0$ removes one copy of them.

	\paragraph{Test and confidence interval.} The statistic $\bar d/\widehat V^{1/2}$ is compared with a Student $t$ distribution with
	\[
	\min(G_{\mathrm{station}},G_{\mathrm{eq}})-1
	=
	\min(39,34)-1
	=
	33
	\]
	degrees of freedom, where $G_{\mathrm{station}}$ and $G_{\mathrm{eq}}$ are the numbers of clusters, and the reported $p$-values are two-sided. The corresponding 95\% confidence interval for the difference of the mean squared errors is $\bar d\pm t_{33;0.975}\widehat V^{1/2}$.

	\paragraph{Effective sample size.} We summarise the effect of the dependence by
	\[
	n_{\mathrm{eff}}
	=
	n\,\frac{\widehat V_{\mathrm{iid}}}{\widehat V},
	\qquad
	\widehat V_{\mathrm{iid}}
	=
	\frac{s_d^2}{n},
	\]
	where $s_d^2$ is the sample variance of the differences $d_{ES}$ and $\widehat V_{\mathrm{iid}}$ is the variance estimator of $\bar d$ under independence. It is the number of independent differences that would give the same variance of $\bar d$, and not a count of stations or earthquakes.

	The same test is used to compare the GMF and the ShakeMap of the same model, with $\hat y^A_{ES}$ and $\hat y^B_{ES}$ the two predictions of that model. For the RMSE of a single model, 95\% confidence intervals are obtained with a percentile bootstrap with 2000 replicates, in which the held-out stations are resampled together with all their records.

	\FloatBarrier

\end{document}